\documentclass[preprint,12pt]{elsarticle}

\usepackage{amsmath,amssymb}
\usepackage{bm}
\usepackage{graphicx}
\usepackage{hyperref}
\usepackage{booktabs}
\usepackage{multirow}
\usepackage{tabularx}
\usepackage{makecell}
\usepackage{float}
\usepackage{subcaption}
\usepackage{caption}
\usepackage{algorithm}
\usepackage{algpseudocode}
\usepackage{listings}
\usepackage{xcolor}
\usepackage{ragged2e}
\usepackage{setspace}
\usepackage[utf8]{inputenc}
\usepackage[modulo]{lineno}

\journal{Computers and Geotechnics}

\begin{document}

\begin{frontmatter}


\title{A Physics-Based World Model for Geotechnical Consolidation}


\author[1]{Yang Yang}
\author[2]{Mingjiao Yan}
\author[1]{Zongliang Zhang}
\author[1]{Xiaozi Lin}
\author[1]{Wenbo Xie}
\author[1]{Dong Pan}
\author[1]{Yihang Xu}
\author[1]{Yuyang Huang}
\affiliation[1]{
    organization={PowerChina Kunming Engineering Corporation Limited},
    city={Kunming},
    postcode={650051},
    state={Yunnan},
    country={China}
}
\affiliation[2]{
    organization={College of Water Conservancy and Hydropower Engineering, Hohai University},
    city={Nanjing},
    postcode={210098},
    state={Jiangsu},
    country={China}
}

\begin{abstract}
Geotechnical consolidation decisions often rely on sparse pore-pressure measurements, leaving the distributed physical state and hydraulic properties uncertain. This study develops a physics-based executable world model that maintains the evolving physical state, latent environment, observations, and engineering actions within a persistent computational representation. Historical observations are used to estimate the consolidation coefficient and reconstruct the pore-pressure field through physics-consistent replay. The reconstructed state is subsequently used for future prediction and stored as a reusable snapshot, from which alternative drainage interventions can be evaluated and optimized. The physical solver reproduces the Terzaghi analytical solution with second-order spatial convergence. Under 10\% measurement noise, the mean relative errors in the estimated consolidation coefficient and the withheld 500-day prediction are 4.84\% and 5.04\%, respectively. Snapshot-based branching allows different interventions to be evaluated from identical initial physical states, and the optimized two-drain configuration reduces the generalized engineering cost by 22.2\% compared with the one-drain alternative. In a closed-loop experiment, incorporating new observations and replaying executed actions reduces the environment estimation error from 13.22\% to 1.73\% and the state-reconstruction error from 7.37\% to 1.03\%. However, replanning based on a single parameter estimate remains slightly infeasible in the hidden reference world. Accounting for residual parameter uncertainty produces feasible plans that satisfy both terminal constraints across all 21 sampled validation environments and in an independently discretized reference simulation. These findings demonstrate the potential of persistent physical-state reconstruction and uncertainty-aware planning for reliable consolidation management under limited monitoring.
\end{abstract}




\begin{highlights}
\item A persistent physics-based world model is developed for geotechnical consolidation.
\item Sparse observations enable distributed state reconstruction and future prediction.
\item Snapshot branching supports consistent intervention comparisons.
\item Goal-directed physical rollouts support constrained drainage optimization.
\item Uncertainty-aware replanning improves decision feasibility after world updating.
\end{highlights}



\end{frontmatter}


\section{Introduction}
\label{sec:introduction}

Consolidation is a time-dependent process that affects the performance of soft-soil foundations, embankments, reclamation fills, and surcharge- or vacuum-assisted ground improvement. Vertical drains are widely used to accelerate excess pore-pressure dissipation and reduce consolidation time \cite{Barron1948,Hansbo1981,IndraratnaEtAl2011,Walker2011}. Reliable prediction of consolidation behavior depends on the hydraulic properties of the soil and the evolution of its pore-pressure field. However, hydraulic properties are often uncertain because of spatial variability, limited site investigation, and scale effects, while the internal pore-pressure distribution can only be partially observed through field monitoring. Engineering decisions must therefore be made with incomplete knowledge of both the soil properties and its current physical state. This creates a need for computational approaches that can reconstruct the evolving consolidation process from limited observations and use the reconstructed state to inform subsequent interventions.

Geotechnical inverse analysis has long been used to estimate uncertain soil parameters from measured responses. Early back-analysis methods established procedures for parameter identification \cite{GiodaSakurai1987}, followed by applications to consolidation problems using settlement and pore-pressure measurements \cite{KimLee1997,NishimuraEtAl2002}. More recent studies have investigated parameter identification from spatiotemporal pore-pressure observations and probabilistic inference of heterogeneous consolidation properties \cite{ZhanYin2025,LiuShi2026}. Bayesian inference, physics-informed modeling, and data assimilation have also been applied to combine field observations with numerical predictions for parameter estimation and model updating \cite{ZhengEtAl2018,TianWang2023,TianEtAl2023,HuangEtAl2023,WangEtAl2024EnKF}. Data-driven probabilistic approaches offer further possibilities for predicting settlement and pore-pressure evolution from monitoring records \cite{LoEtAl2023}. These methods have improved the estimation of uncertain soil properties and the prediction of consolidation responses, providing an important basis for observation-informed geotechnical analysis.

Digital twins have attracted increasing interest in geotechnical engineering as a means of connecting numerical models with field monitoring and engineering decisions. Recent reviews have examined their applications to model updating, prediction, data integration, and decision support, while also discussing the difficulties of practical implementation \cite{WangRezaeiHicks2025,TanEtAl2025,BabanagarEtAl2025}. Probabilistic digital-twin frameworks have been developed to account for different sources of uncertainty in geotechnical prediction and decision-making \cite{CotoarbaEtAl2025}. In consolidation engineering, field measurements and ensembles of finite-element simulations have been combined for real-time updating of three-dimensional settlement predictions \cite{TianWangZhang2025}. Monitoring-based updating has also been investigated for land reclamation and deep-excavation problems, including closed-loop prediction and risk assessment \cite{PanEtAl2026,PanEtAl2026ClosedLoop}. The underlying principle of adapting engineering decisions to observed ground behavior can be traced to the observational method \cite{Peck1969}, and has recently been extended to risk-based sequential optimization of embankment surcharging \cite{BismutEtAl2024}. Together, these studies show how field monitoring and numerical prediction can support decisions as new information becomes available.

A related concept in artificial intelligence is the world model, which represents environmental dynamics and predicts the consequences of possible actions. Early neural world models introduced learned internal representations of system dynamics \cite{HaSchmidhuber2018}. Subsequent approaches, including PlaNet and Dreamer, used predicted trajectories for planning and behavior optimization \cite{HafnerEtAl2019,hafner2019dream}, while MuZero and DreamerV3 demonstrated the broader potential of learned dynamics for sequential decision-making \cite{SchrittwieserEtAl2020,HafnerEtAl2025}. Recent Physical AI research has further emphasized the importance of physical consistency, partial observability, uncertainty, and action-conditioned prediction in closed-loop systems \cite{KirchnerEtAl2026}. Unlike learned world models, however, a model of a geotechnical system can use established governing equations to predict its physical evolution. Numerical solvers for partial differential equation (PDE), PDE-constrained optimization, and differentiable simulation already provide the mathematical and computational tools needed for forward prediction, parameter inference, and engineering optimization \cite{HinzeEtAl2009,BelbutePeresEtAl2018,HuEtAl2020}. Combining these capabilities with persistent physical-state management offers a possible route to world modeling in geotechnical engineering without replacing established physical models with learned dynamics.

Although substantial progress has been made in inverse analysis, digital twins, and adaptive engineering optimization, further work is needed to connect physical-state reconstruction with repeated evaluation and execution of engineering interventions in consolidation problems. Parameter estimation and predictive updating provide information about the current system, but engineering planning also requires a consistent way to examine alternative future actions from the same reconstructed state. This requires the computational model to preserve the inferred soil properties, distributed pore-pressure field, physical time, and intervention history. Moreover, once an intervention has been partially implemented, subsequent predictions must reflect both the actions already executed and the newly available observations. A further difficulty is that improved parameter estimation does not necessarily lead to feasible engineering decisions. Residual uncertainty in the hydraulic environment, together with numerical approximation errors, may affect whether a planned intervention satisfies the prescribed physical constraints. These considerations motivate a physics-based framework in which reconstruction, future prediction, intervention evaluation, and adaptive planning operate on a common evolving physical representation.

This study develops a physics-based executable world model for geotechnical consolidation, in which the hydraulic environment and distributed pore-pressure state are reconstructed from sparse observations and retained for subsequent prediction and planning. Historical measurements are used to estimate the unknown consolidation properties, followed by physical replay to recover the current distributed state. The reconstructed state is stored as a reusable snapshot, allowing alternative drainage interventions to be simulated and compared from identical initial conditions. Constrained optimization is then used to identify engineering plans that satisfy prescribed performance requirements. After partial execution of a planned intervention, the model is updated using new observations and the recorded action history, enabling both point-estimate and uncertainty-aware replanning. The proposed framework is examined through a series of numerical experiments covering physical verification, parameter and state reconstruction, prediction beyond the observation window, counterfactual intervention evaluation, drainage optimization, and closed-loop decision-making under uncertainty.

\section{Physics-based geotechnical world model}
\label{sec:method}

A world model represents the state of an environment and how that state changes over time or in response to Actions. When the state is only partially observed, it must be reconstructed from measurements and the history of executed Actions. The reconstructed model can then predict future states and evaluate proposed interventions without implementing them in the physical system. 

\begin{figure}[H]
\centering
\includegraphics[width=\textwidth]{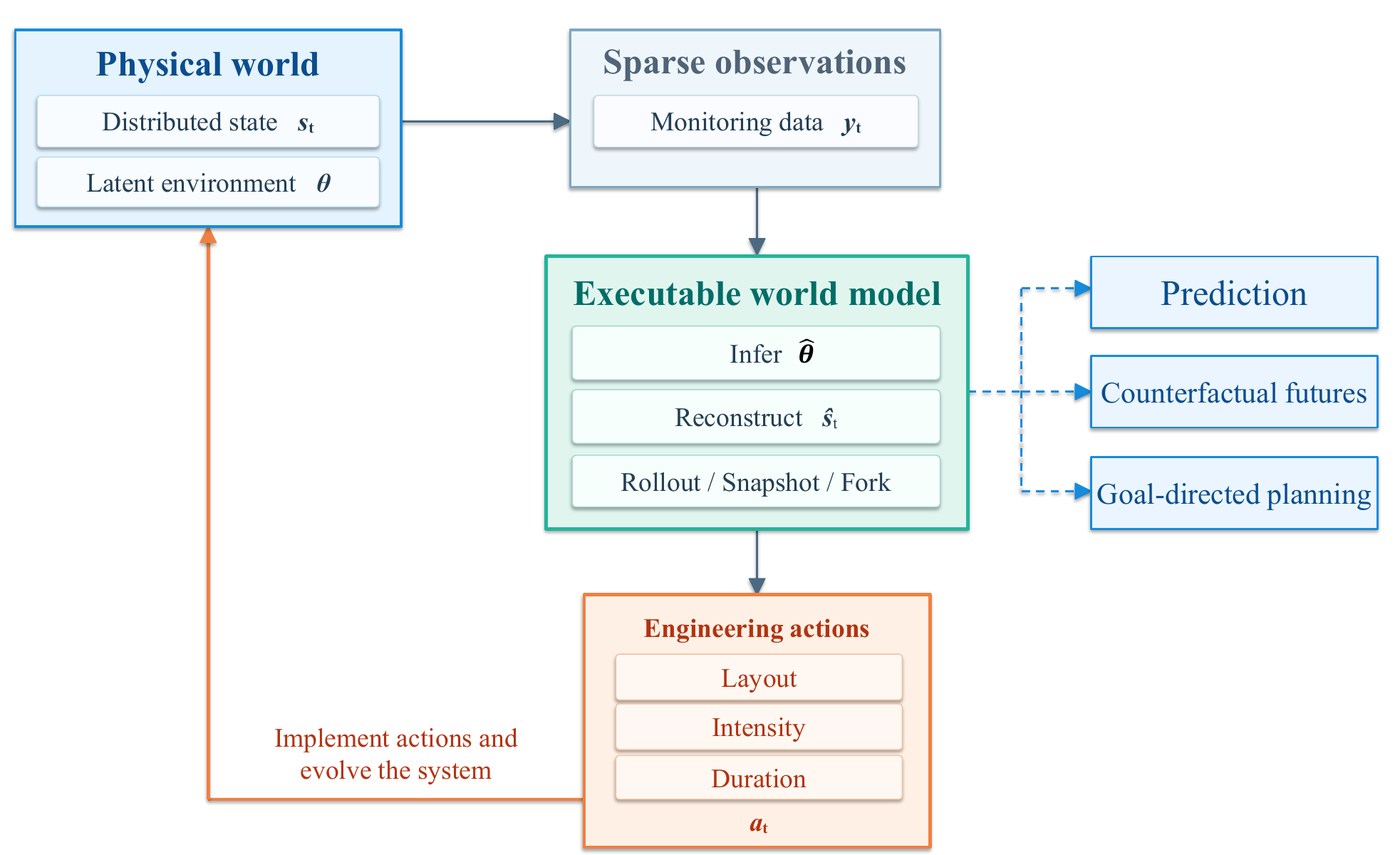}
\caption{\textbf{World modeling under partial observability.} Observations are used to reconstruct the current physical state, from which future evolution and candidate engineering Actions are evaluated. Executed Actions influence subsequent states and observations.}
\label{fig:world_model_principle}
\end{figure}

Fig.~\ref{fig:world_model_principle} illustrates the principle of world modeling. Sparse observations provide information for inferring the latent environment and reconstructing the current physical state. Starting from this reconstructed state, the world model supports forward prediction, snapshot storage, and independent rollouts under alternative Actions. These simulated futures can be compared to guide decision-making, while selected Actions are implemented in the physical world, changing its subsequent evolution. New observations can then be used to update the internal representation, forming a closed-loop process linking observation, prediction, decision-making, and execution.

In this study, the environment is a consolidating soil domain, and its evolution is governed by a numerical solution of the consolidation equation. The physical state, uncertain parameters, observations, and intervention history are maintained together so that the reconstructed world can be resumed and queried for engineering decisions.

\subsection{Executable geotechnical world representation}
\label{subsec:world_representation}

The geotechnical world is represented as
\begin{equation}
\mathcal{G}
=
\left(
\mathcal{S},
\mathcal{O},
\mathcal{A},
\Theta,
\mathcal{T},
\mathcal{H}
\right),
\label{eq:geotechnical_environment}
\end{equation}
where $\mathcal{S}$, $\mathcal{O}$, and $\mathcal{A}$ are the physical state, observation, and engineering Action spaces, respectively; $\Theta$ is the latent-environment space; $\mathcal{T}$ is the physical transition operator; and $\mathcal{H}$ maps physical states to observations. The transition operator is one component of the world model, rather than the complete model.

\begin{figure}[H]
\centering
\includegraphics[width=\textwidth]{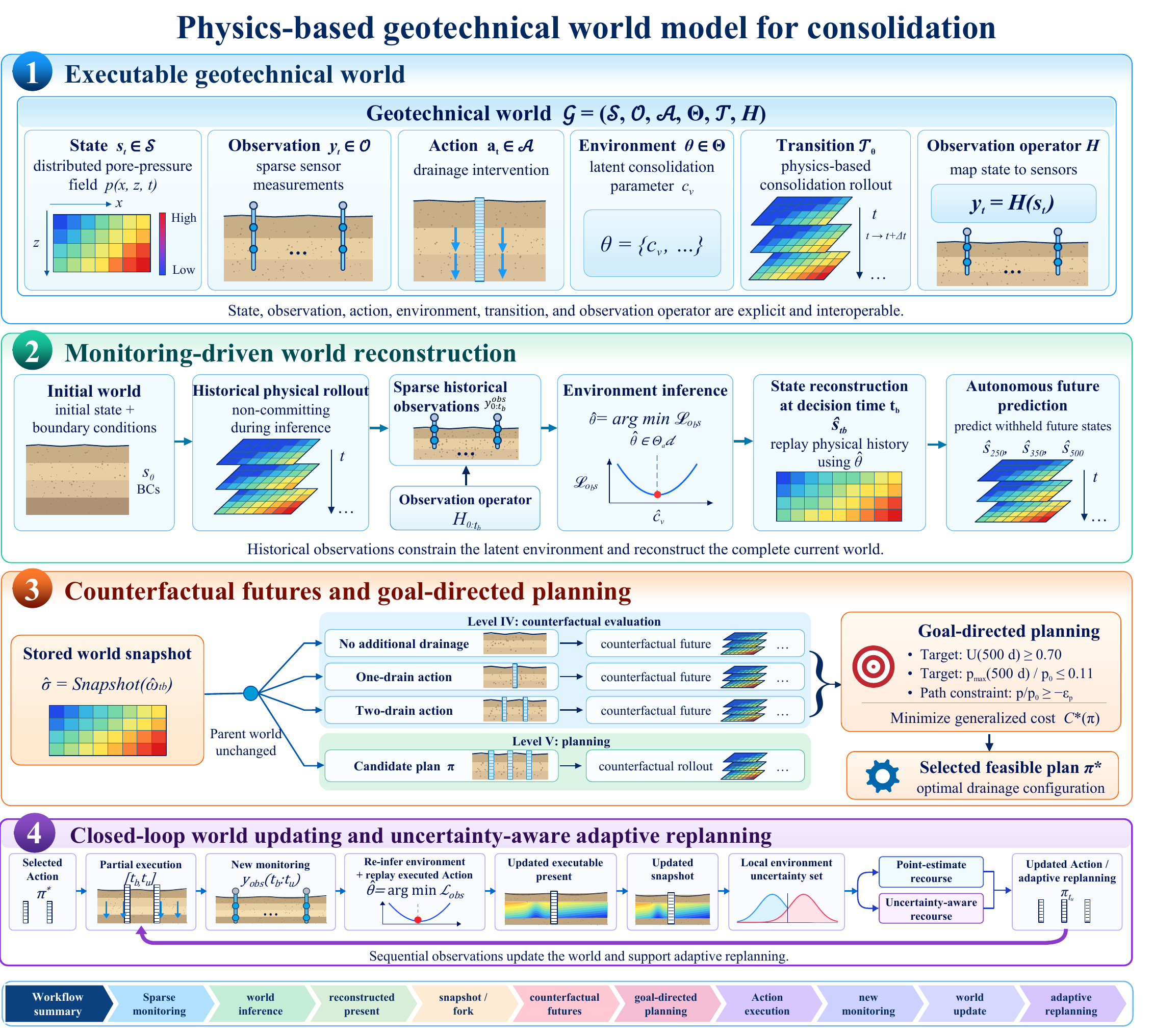}
\caption{\textbf{Architecture of the physics-based geotechnical world model.} (1) Executable representation of the physical state, observations, engineering Actions, latent environment, physical transition, and observation operator. (2) Monitoring-driven inference of the latent environment and reconstruction of the distributed physical state, followed by autonomous future prediction. (3) Snapshot-based evaluation of alternative intervention-conditioned futures and goal-directed engineering planning. (4) Closed-loop world updating using new observations and executed Action histories, followed by uncertainty-aware adaptive replanning.}
\label{fig:world_model_architecture}
\end{figure}

Fig.~\ref{fig:world_model_architecture} shows the computational workflow. Historical observations are used to estimate the unknown environment and reconstruct the current distributed state. The reconstructed world is then used for future prediction, snapshot-based evaluation of alternative interventions, and goal-directed drainage planning. Following partial execution of the selected Action, new observations and the executed Action history are used to update the inferred environment and reconstruct the current physical state. The updated world subsequently supports uncertainty-aware adaptive replanning, allowing engineering decisions to be revised as new monitoring information becomes available.

For the consolidation problems considered here, the complete excess pore-pressure field forms the physical state, the coefficient of consolidation is treated as the latent environmental parameter, and sparse pore-pressure measurements provide observations,
\begin{equation}
\bm{s}_t
=
\operatorname{vec}\!\left[p(\bm{x},t)\big|_{\Omega_h}\right],
\qquad
\bm{\theta}
=
\{c_v\},
\qquad
\bm{y}_t
=
\mathcal{H}
\left[
\bm{s}_t
\right]
+
\bm{\epsilon}_t.
\label{eq:world_components}
\end{equation}
where $\Omega_h$ denotes the physical-grid sampling points and $\operatorname{vec}$ arranges the corresponding pressure values into the discrete state vector $\bm{s}_t$. The parameter set $\bm{\theta}$ contains the consolidation coefficient $c_v$, $\bm{y}_t$ is the observation vector, $\mathcal{H}$ maps the pressure state to sensor measurements, and $\bm{\epsilon}_t$ represents observation error.

The components have distinct roles: a change in sensor layout affects $\mathcal{H}$, a change in $c_v$ affects the propagation of the pressure field, and an engineering Action changes its subsequent evolution without altering the preceding history.

The physical transition over one propagation interval is written abstractly as
\begin{equation}
\bm{s}_{t+\Delta t}
=
\mathcal{T}_{\bm{\theta}}
\left(
\bm{s}_t,
\bm{a}_t
\right),
\label{eq:world_transition}
\end{equation}
where $\bm{s}_t$ is the complete distributed state, $\bm{\theta}$ defines the latent physical environment, and $\bm{a}_t\in\mathcal{A}$ denotes an optional engineering Action.

Repeated application of the transition generates an Action-conditioned rollout,
\begin{equation}
\mathcal{R}_{t_0:T}
=
\left\{
\bm{s}_{t_0},
\bm{s}_{t_1},
\ldots,
\bm{s}_{t_N}
\right\},
\qquad
\bm{s}_{t_{n+1}}
=
\mathcal{T}_{\bm{\theta}}
\left(
\bm{s}_{t_n},
\bm{a}_{t_n}
\right),
\label{eq:world_rollout}
\end{equation}
where $t_N=T$.

The live persistent world state retains the information required for deterministic continuation,
\begin{equation}
\bm{\omega}_t
=
\left(
\bm{s}_t,
t,
\bm{\theta},
\bm{a}^{\mathrm{hist}}_{0:t}
\right),
\label{eq:persistent_world}
\end{equation}
where $\bm{a}^{\mathrm{hist}}_{0:t}$ records the Actions executed up to time $t$, including any prescribed baseline operation before the first intervention. Retaining these quantities allows the computation to resume from a stored state or to generate independent future trajectories without repeating the preceding simulation.

\subsection{Physics-based consolidation transition}
\label{subsec:physical_transition}

The physical system considered here is a saturated soil domain in which excess pore pressure dissipates over time. Established consolidation dynamics are used to construct the state-transition operator.

The world-model calculations require many forward simulations for parameter estimation and intervention evaluation. For the homogeneous linear problems studied here, a transform-kernel formulation is convenient because the diffusion operator is diagonal in transform space and each mode can be propagated analytically over a prescribed time interval. This permits repeated propagation from stored states and provides an explicit dependence on the consolidation coefficient. The selection reflects the repeated-simulation requirements of the present study; no general computational advantage over finite-element or finite-difference methods is assumed.

For the homogeneous isotropic problems considered here, excess pore-water pressure satisfies
\begin{equation}
\frac{\partial p(\bm{x},t)}{\partial t}
=
c_v\nabla^2p(\bm{x},t)
+
q(\bm{x},t),
\qquad
p(\bm{x},0)
=
p_0(\bm{x}),
\label{eq:consolidation_equation}
\end{equation}
where $c_v>0$ is the coefficient of consolidation and $q(\bm{x},t)$ denotes an externally prescribed hydraulic source or sink.

The physical boundary is decomposed into drained and impermeable portions,
\begin{equation}
\begin{aligned}
\partial\Omega&=\Gamma_D\cup\Gamma_N,
&\Gamma_D\cap\Gamma_N&=\varnothing,\\
p&=p_D\quad\text{on }\Gamma_D,
&\bm{n}\cdot\nabla p&=0\quad\text{on }\Gamma_N,
\end{aligned}
\label{eq:consolidation_boundaries}
\end{equation}
where $\partial\Omega$ denotes the physical boundary, $\Gamma_D$ and $\Gamma_N$ are the drained and impermeable boundary portions, respectively, $p_D$ is the prescribed pore pressure on $\Gamma_D$, and $\bm{n}$ is the outward unit normal vector. The condition $\bm{n}\cdot\nabla p=0$ represents zero normal flow across the impermeable boundary.

The latent environment is restricted to the effective coefficient $c_v$. Under the adopted consolidation equation, the pore-pressure observations identify their combined influence rather than hydraulic conductivity and compressibility separately. The drained boundaries in the present benchmarks have $p_D=0$.

The transition uses the transform-kernel propagation method developed in our previous work \cite{yang2026optixde}. Its main components are given below; the implementation is verified against the Terzaghi solution in Section~\ref{subsec:terzaghi}.

On the extended computational domain, the pressure field is represented in transform space as
\begin{equation}
p(\bm{x},t)
=
\sum_{\bm{k}}
\widehat{p}_{\bm{k}}(t)
\exp
\left(
i\bm{k}\cdot\bm{x}
\right),
\qquad
\widehat{\nabla^2p}_{\bm{k}}
=
-
|\bm{k}|^2
\widehat{p}_{\bm{k}},
\label{eq:pressure_transform}
\end{equation}
where $\bm{k}$ is the spatial wave-number vector and $\widehat{p}_{\bm{k}}$ is the corresponding modal coefficient.

Substitution into Eq.~\eqref{eq:consolidation_equation} gives
\begin{equation}
\frac{\mathrm{d}\widehat{p}_{\bm{k}}}{\mathrm{d}t}
=
-
c_v
|\bm{k}|^2
\widehat{p}_{\bm{k}}
+
\widehat{q}_{\bm{k}}(t).
\label{eq:modal_consolidation}
\end{equation}

For a hydraulic source or engineering Action that is piecewise constant over one propagation interval $\Delta t$, the modal equation is integrated analytically as
\begin{equation}
\widehat{p}_{\bm{k}}^{\,n+1}
=
G_{\bm{k}}
\widehat{p}_{\bm{k}}^{\,n}
+
\Phi_{\bm{k}}
\widehat{q}_{\bm{k}}^{\,n},
\qquad
G_{\bm{k}}
=
\exp
\left(
-c_v
|\bm{k}|^2
\Delta t
\right),
\label{eq:kernel_step}
\end{equation}
where
\begin{equation}
\Phi_{\bm{k}}
=
\begin{cases}
\displaystyle
\frac{
1-G_{\bm{k}}
}{
c_v|\bm{k}|^2
},
&
|\bm{k}|\neq0,
\\[8pt]
\Delta t,
&
|\bm{k}|=0.
\end{cases}
\label{eq:source_kernel}
\end{equation}

The updated physical state is recovered by the inverse transform,
\begin{equation}
p^{n+1}(\bm{x})
=
\mathcal{F}^{-1}
\left[
\widehat{p}_{\bm{k}}^{\,n+1}
\right].
\label{eq:inverse_transform}
\end{equation}

For the rectangular consolidation domains considered in this study, the physical domain is continued periodically through symmetry extensions compatible with the prescribed boundary conditions. In the horizontal direction, the impermeable boundaries at $x=0$ and $x=L$ are represented by an even reflection over a $2L$ periodic extension. In the vertical direction, the drained boundary at $z=0$ and impermeable boundary at $z=H$ are represented by an odd/even continuation over a $4H$ periodic extension. The Fourier wave numbers in Eqs.~\eqref{eq:pressure_transform}--\eqref{eq:source_kernel} are therefore defined on this extended computational domain. The construction preserves the prescribed zero-pressure condition at the drained surface and the zero-normal-gradient condition at the impermeable boundaries while retaining a transform-diagonal diffusion operator.

The underlying propagation method also supports embedded-boundary treatments \cite{yang2026optixde}. Here, only the symmetry extension is used to construct $\mathcal{T}_{\bm{\theta}}$.

\begin{figure}[H]
\centering
\includegraphics[width=\textwidth]{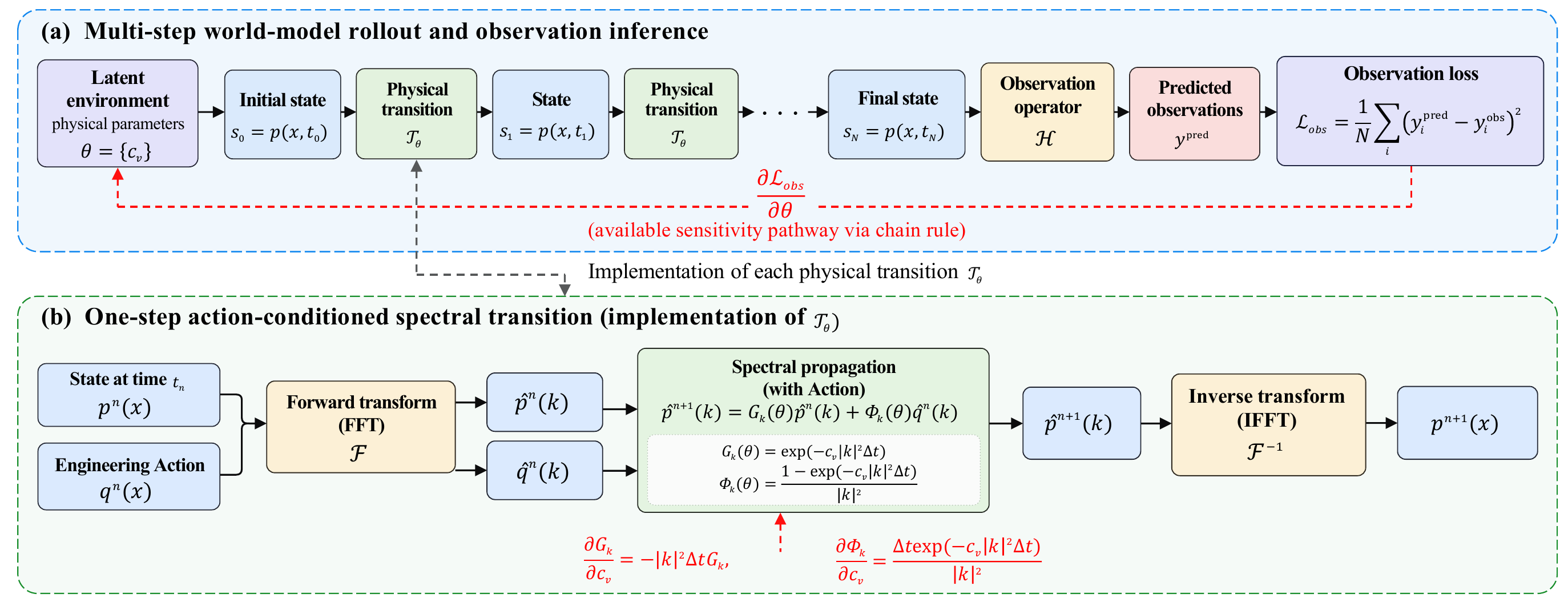}
\caption{\textbf{Differentiable world-model rollout and spectral physical transition.} (a) Multi-step physical rollout, observation inference, and the sensitivity pathway with respect to the latent consolidation parameter. (b) Implementation of an action-conditioned physical transition using Fourier spectral propagation, including the forward transform, modal evolution, and inverse transform.}
\label{fig:differentiable_rollout}
\end{figure}

The analytical propagation kernel is differentiable with respect to the latent consolidation parameter. For the intervention-free inference interval considered here,
\begin{equation}
\frac{\partial G_{\bm{k}}}{\partial c_v}
=
-
|\bm{k}|^2
\Delta t\,
G_{\bm{k}},
\label{eq:kernel_cv_gradient}
\end{equation}
so sensitivities can be propagated over successive time intervals. Although this property permits gradient-based inference, the low-dimensional optimization problems in this study do not require end-to-end gradient optimization. The associated computational path is shown in Fig.~\ref{fig:differentiable_rollout}.

\subsection{Partial observation and world inference}
\label{subsec:world_inference}

The complete spatial pressure field is generally unavailable in geotechnical monitoring. Instead, the physical world is observed through a finite sensor set
\begin{equation}
\mathcal{X}_s
=
\left\{
\bm{x}_1,
\ldots,
\bm{x}_{N_s}
\right\},
\qquad
\mathcal{T}_s
=
\left\{
t_1,
\ldots,
t_{N_t}
\right\},
\end{equation}
with measurements
\begin{equation}
y_{ij}^{\mathrm{obs}}
=
p(\bm{x}_i,t_j)
+
\epsilon_{ij},
\qquad
i=1,\ldots,N_s,
\qquad
j=1,\ldots,N_t,
\label{eq:sparse_observation}
\end{equation}
where $\epsilon_{ij}$ denotes measurement error.

Let $\mathcal{H}$ denote the instantaneous spatial observation operator and $\mathcal{H}_{0:t_b}$ its stacked application over the prescribed sensor locations and historical observation times. The monitoring record available before the decision time is therefore
\begin{equation}
\bm{y}_{0:t_b}^{\mathrm{obs}}
=
\mathcal{H}_{0:t_b}
\left[
\mathcal{R}_{0:t_b}
\right]
+
\bm{\epsilon}.
\label{eq:observation_operator}
\end{equation}

Only measurements at $t\leq t_b$ are used for inference. Later observations and reference states are reserved for independent prediction assessment.

For a candidate environment $\bm{\theta}$, the physical world is propagated from the prescribed initial state and sampled using the same historical observation operator,
\begin{equation}
\bm{y}^{\mathrm{pred}}
\left(
\bm{\theta}
\right)
=
\mathcal{H}_{0:t_b}
\left[
\mathcal{R}_{0:t_b}
\left(
\bm{\theta}
\right)
\right].
\label{eq:predicted_observations}
\end{equation}

The latent environment is sought within a physically admissible set $\Theta_{\mathrm{ad}}$. For the present consolidation problem,
\begin{equation}
\Theta_{\mathrm{ad}}
=
\left\{
c_v\in\mathbb{R}
:
c_v>0
\right\}.
\label{eq:admissible_environment}
\end{equation}

The inferred environment is obtained by minimizing the mismatch between predicted and measured historical observations,
\begin{equation}
\widehat{\bm{\theta}}
=
\arg\min_{
\bm{\theta}
\in
\Theta_{\mathrm{ad}}
}
\mathcal{L}_{\mathrm{obs}}
\left(
\bm{\theta}
\right),
\qquad
\mathcal{L}_{\mathrm{obs}}
=
\frac{1}{N_{\mathrm{obs}}}
\sum_{m=1}^{N_{\mathrm{obs}}}
\left[
\frac{y_m^{\mathrm{pred}}-y_m^{\mathrm{obs}}}{p_0}
\right]^2,
\label{eq:environment_inverse}
\end{equation}
where $N_{\mathrm{obs}}=N_sN_t$ and $p_0$ is the reference initial-pressure amplitude ($100~\mathrm{kPa}$ in the numerical examples). This constant normalization does not change the minimizer.

In the controlled consolidation study considered here,
\begin{equation}
\bm{\theta}
=
\{c_v\},
\end{equation}
and inference therefore involves one effective consolidation coefficient. This setting allows the state-management and decision-making operations to be examined without introducing a separate inverse-analysis method.

Because $c_v$ enters the physical transition explicitly, the historical rollout defines a differentiable mapping from the latent environment to the sparse observations. If gradient-based environment inference is employed, the observation-loss sensitivity can formally be written as
\begin{equation}
\frac{\partial\mathcal{L}_{\mathrm{obs}}}{\partial c_v}
=
\frac{\partial\mathcal{L}_{\mathrm{obs}}}{\partial\mathcal{R}}
\frac{\partial\mathcal{R}}{\partial c_v},
\label{eq:cv_gradient}
\end{equation}
with $\partial\mathcal{R}/\partial c_v$ obtained through successive differentiable physical transitions.

Parameter estimation uses the governing consolidation equation directly, without a learned surrogate. The estimated parameter $\widehat{\bm{\theta}}$ is then retained for reconstruction of the pressure field at the decision time.

\subsection{World reconstruction and autonomous future prediction}
\label{subsec:world_reconstruction}

After estimating $\widehat{\bm{\theta}}$, the prescribed initial state is propagated to the decision time $t_b$ under the inferred environment. The resulting pressure field is
\begin{equation}
\widehat{\bm{s}}_{t_b}
=
\operatorname{StateAt}
\left[
\operatorname{Rollout}
\left(
\bm{s}_0,
\widehat{\bm{\theta}}
\right),
t_b
\right].
\label{eq:inferred_state}
\end{equation}

The reconstructed live world at $t_b$ is therefore
\begin{equation}
\widehat{\bm{\omega}}_{t_b}
=
\left(
\widehat{\bm{s}}_{t_b},
t_b,
\widehat{\bm{\theta}},
\bm{a}^{\mathrm{hist}}_{0:t_b}
\right),
\label{eq:identified_world}
\end{equation}
where $\widehat{\bm{\theta}}$ describes the inferred latent environment, $\widehat{\bm{s}}_{t_b}$ is the reconstructed current distributed state, and $\bm{a}^{\mathrm{hist}}_{0:t_b}$ records the known pre-decision Action history.

Because the initial condition and pre-decision Action history are prescribed, the distributed state is reconstructed by replay rather than by estimating each pressure degree of freedom separately. This reconstruction provides the initial state for subsequent prediction and intervention evaluation.

After reconstruction at $t_b$, measurements at $t>t_b$ are not introduced into subsequent prediction. The autonomous future under continuation without an additional engineering intervention is
\begin{equation}
\widehat{\mathcal{R}}_{t_b:T}^{(0)}
=
\operatorname{Rollout}
\left(
\widehat{\bm{\omega}}_{t_b},
\bm{a}^{(0)}
\right),
\label{eq:unseen_future}
\end{equation}
where $\bm{a}^{(0)}$ denotes continuation without additional drainage.

The predicted state at a future time $T>t_b$ is
\begin{equation}
\widehat{\bm{s}}_{T}^{(0)}
=
\operatorname{StateAt}
\left[
\widehat{\mathcal{R}}_{t_b:T}^{(0)},
T
\right].
\label{eq:future_state}
\end{equation}

Comparison with the withheld reference states assesses prediction beyond the observation window, rather than agreement with the measurements already used for inference.

\section{Counterfactual intervention and goal-directed planning}
\label{sec:intervention_planning}

The reconstructed state at $t_b$ is also used to evaluate alternative engineering interventions. All intervention simulations begin from the same stored state, allowing their predicted consequences to be compared before a plan is selected.


\subsection{Programmable engineering interventions}
\label{subsec:engineering_intervention}

Future engineering operations are introduced through the Action space $\mathcal{A}$. In the present consolidation problem, auxiliary drainage is represented as an additive hydraulic sink,
\begin{equation}
q_d(\bm{x},t)
=
-
\sum_{j=1}^{N_d}
a_j(t)
\chi_j(\bm{x}),
\label{eq:drainage_action}
\end{equation}
where $N_d$ is the number of drainage units, $a_j(t)$ is the prescribed drainage intensity (pressure per unit time), and $\chi_j(\bm{x})$ is a dimensionless spatial Action profile. The sink is an idealized control term rather than an explicit model of radial flow to a physical vertical drain.

An Action changes the source term after intervention begins, while the inferred consolidation coefficient and earlier Action history remain fixed.

For the two-dimensional experiments, the physical-domain profile of a drainage unit centred at
\begin{equation}
\xi_j
=
\frac{x_{d,j}}{L}
\end{equation}
is represented by
\begin{equation}
\chi_j(x,z)
=
\exp
\left[
-
\left(
\frac{x/L-\xi_j}{w_d/L}
\right)^4
\right]
\sin
\left(
\frac{\pi z}{2H}
\right),
\label{eq:drainage_profile}
\end{equation}
where $w_d$ is the characteristic physical horizontal width of the drainage zone, so that $w_d/L$ denotes its normalized width. The Action field is continued onto the extended computational domain using the same symmetry construction as the pressure state so that its spatial structure remains compatible with the governing boundary representation.

The physical propagation interval and engineering Action interval are separated so that one prescribed Action may remain fixed over multiple physical transitions. For the finite-duration interventions considered here,
\begin{equation}
a_j(t)
=
\begin{cases}
A_j,
&
t_b
\leq
t
<
t_b+T_d,
\\
0,
&
\text{otherwise},
\end{cases}
\label{eq:finite_drainage_action}
\end{equation}
where $A_j$ is the prescribed drainage intensity and $T_d$ is the intervention duration. The examples use $T_d=120~\mathrm{d}$. Drain number, location, and intensity are specified for prescribed-action comparisons or varied as planning decisions.

\subsection{Snapshot-based counterfactual futures}
\label{subsec:counterfactual}

At the decision time, the reconstructed live world is checkpointed as
\begin{equation}
\widehat{\sigma}_{t_b}
=
\operatorname{Snapshot}
\left(
\widehat{\bm{\omega}}_{t_b}
\right),
\label{eq:snapshot}
\end{equation}
where the snapshot retains the distributed state, physical time, inferred environment, and executed Action history needed to resume the simulation.

The snapshot defines a common physical present from which independent future worlds can be generated. For a candidate Action sequence $\bm{a}^{(j)}$, the corresponding future trajectory is
\begin{equation}
\mathcal{R}^{(j)}_{t_b:T}
=
\operatorname{Rollout}
\left[
\operatorname{Fork}
\left(
\widehat{\sigma}_{t_b}
\right),
\bm{a}^{(j)}
\right],
\qquad
j
=
0,
\ldots,
N_b-1.
\label{eq:counterfactual_rollout}
\end{equation}

Each branch begins with the same distributed state, inferred parameter, physical time, and preceding Action history. Branches differ only in the Actions applied after $t_b$, and their execution does not modify the stored parent snapshot. In this study, counterfactual evaluation means comparing these intervention-conditioned future simulations from a common reconstructed state.

\subsection{Goal-directed planning and engineering evaluation}
\label{subsec:world_planning}

Let $\pi\in\Pi$ denote a candidate engineering plan, including the intervention family and continuous design variables. Its predicted trajectory is
\begin{equation}
\mathcal{R}^{(\pi)}_{t_b:T}
=
\operatorname{Rollout}
\left[
\operatorname{Fork}
\left(
\widehat{\sigma}_{t_b}
\right),
\bm{a}(\pi)
\right].
\label{eq:plan_rollout}
\end{equation}

The goal-directed planning problem is formulated as
\begin{equation}
\begin{aligned}
\pi^{*}
&=
\arg\min_{\pi\in\Pi}
J\left(\mathcal{R}^{(\pi)}_{t_b:T},\pi\right),\\
\text{subject to}\quad
&g_m\left(\mathcal{R}^{(\pi)}_{t_b:T},\pi\right)\leq 0,
\quad m=1,\ldots,M,
\end{aligned}
\label{eq:general_world_planning}
\end{equation}
where $J$ is the engineering objective and $g_m$ denotes a terminal or pathwise constraint. Each objective and constraint evaluation requires a physical rollout for the corresponding intervention variables; the initial state and inferred environment are held fixed across candidate plans.

Engineering performance is evaluated through scalar functionals of the distributed excess pore-pressure field. The pressure-based average consolidation indicator and maximum remaining excess pore pressure are defined as
\begin{equation}
U(t)
=
1-
\frac{
\displaystyle\int_{\Omega}p(\bm{x},t)\,\mathrm{d}\Omega
}{
\displaystyle\int_{\Omega}p(\bm{x},0)\,\mathrm{d}\Omega
},
\qquad
p_{\max}(t)
=
\max_{\bm{x}\in\Omega}p(\bm{x},t).
\label{eq:engineering_indicators}
\end{equation}

For the nonuniform two-dimensional examples, $U$ is a pressure-based measure of average excess-pressure dissipation, not a settlement-based degree of consolidation. Both $U$ and $p_{\max}$ are computed from the pressure field. The intervention families, constraints, and cost function are specified in Level V.

\subsection{Closed-loop world updating and uncertainty-aware recourse}
\label{subsec:closed_loop_world_update}

At an update time $t_u>t_b$, new observations are combined with earlier measurements, accounting for the Actions $\bm{a}_{t_b:t_u}^{\mathrm{exec}}$ executed since $t_b$. The consolidation parameter is re-estimated as
\begin{equation}
\widehat{\bm{\theta}}_{t_u}
=
\arg\min_{\bm{\theta}\in\Theta_{\mathrm{ad}}}
\mathcal{L}_{\mathrm{obs}}^{(u)}
\left(
\bm{\theta};
\bm{y}_{0:t_u}^{\mathrm{obs}},
\bm{a}_{t_b:t_u}^{\mathrm{exec}}
\right).
\label{eq:closed_loop_environment_update}
\end{equation}

The updated distributed state is reconstructed by replaying the physical transition from the initial state:
\begin{equation}
\widehat{\bm{s}}_{t_u}
=
\operatorname{StateAt}
\left[
\operatorname{Rollout}
\left(
\bm{s}_0,
\widehat{\bm{\theta}}_{t_u},
\bm{a}_{0:t_u}^{\mathrm{hist}}
\right),
t_u
\right],
\label{eq:closed_loop_state_update}
\end{equation}
where $\bm{a}_{0:t_u}^{\mathrm{hist}}$ includes the intervention-free period before $t_b$ and the executed Actions thereafter. The updated executable world is
\begin{equation}
\widehat{\bm{\omega}}_{t_u}
=
\left(
\widehat{\bm{s}}_{t_u},
t_u,
\widehat{\bm{\theta}}_{t_u},
\bm{a}^{\mathrm{hist}}_{0:t_u}
\right).
\label{eq:updated_executable_world}
\end{equation}

For the one-parameter consolidation problem, local environment uncertainty is estimated in $x=\log_{10}(c_v/c_{v,\mathrm{ref}})$ using the Jacobian $\bm{J}=\partial\bm{r}/\partial x$ of the normalized residual vector at the updated estimate, with $c_{v,\mathrm{ref}}=1~\mathrm{m^2/s}$ (so $x$ equals the base-10 logarithm of the SI numerical value of $c_v$). The approximate standard error is
\begin{equation}
s_x
=
\frac{\sigma_r}{\sqrt{\bm{J}^{\mathsf T}\bm{J}}},
\qquad
\sigma_r
=
\max\left[
\frac{\sigma_{\mathrm{obs}}}{p_0},
\sqrt{\frac{\bm{r}^{\mathsf T}\bm{r}}{N_r}}
\right],
\label{eq:local_environment_uncertainty}
\end{equation}
where $N_r$ is the number of normalized residuals. The local $(1-\alpha_u)$ uncertainty interval is
\begin{equation}
\mathcal{I}_x
=
\left[
\widehat{x}-z_{1-\alpha_u/2}s_x,
\widehat{x}+z_{1-\alpha_u/2}s_x
\right]
\cap
\left[
\log_{10}\left(c_v^{\min}/c_{v,\mathrm{ref}}\right),
\log_{10}\left(c_v^{\max}/c_{v,\mathrm{ref}}\right)
\right].
\label{eq:local_environment_interval}
\end{equation}

This interval defines a local planning uncertainty set rather than a Bayesian posterior distribution. At the second decision, the installed drainage family and locations remain fixed, while the remaining operating intensity and duration may be adjusted. Let $\mathcal{D}=\{T_0,T_0+\Delta T,\ldots\}$ denote the admissible remaining durations and $\Theta_u^{\mathrm{plan}}$ the lower, centre, and upper environments derived from Eq.~\eqref{eq:local_environment_interval}. The lexicographic recourse rule first selects the shortest duration admitting a feasible intensity across all planning environments:
\begin{equation}
T_{\mathrm{rem}}^{*}
=
\min
\left\{
T\in\mathcal{D}:
\exists a\in\mathcal{A}_r
\ \mathrm{s.t.}\
g_m\!\left(
\mathcal{R}_{t_u:T_f}^{(a,T,\bm{\theta})}
\right)\leq0,
\ \forall m,
\ \forall\bm{\theta}\in\Theta_u^{\mathrm{plan}}
\right\}.
\label{eq:robust_recourse_duration}
\end{equation}

The minimum feasible intensity is then selected for that duration:
\begin{equation}
a^{*}
=
\min
\left\{
a\in\mathcal{A}_r:
g_m\!\left(
\mathcal{R}_{t_u:T_f}^{(a,T_{\mathrm{rem}}^{*},\bm{\theta})}
\right)\leq0,
\ \forall m,
\ \forall\bm{\theta}\in\Theta_u^{\mathrm{plan}}
\right\}.
\label{eq:robust_recourse_intensity}
\end{equation}
Here, $T$ denotes the remaining Action duration and $T_f$ the prescribed terminal evaluation time. Engineering cost is reported after recourse selection but does not determine the duration hierarchy. Level VI uses three representative environments for planning and $21$ logarithmically spaced environments for post-selection validation.

\subsection{Algorithmic implementation}
\label{subsec:algorithmic_implementation}

Algorithm~\ref{alg:world_model_workflow} summarizes the sequence of inference, state reconstruction, prediction, intervention planning, execution, and updating. Candidate parameter values and plans are evaluated using independent trial rollouts, while only the selected Action changes the live physical trajectory. New observations enter the model at their acquisition times.

\begin{algorithm}[H]
\caption{Physics-based geotechnical world-model workflow}
\label{alg:world_model_workflow}
\begin{algorithmic}[1]

\State Initialize the physical world $\mathcal{G}$ and observation operator $\mathcal{H}$
\State Acquire historical observations $\bm{y}_{0:t_b}^{\mathrm{obs}}$

\State Infer $\widehat{\bm{\theta}}_{t_b}$ by minimizing $\mathcal{L}_{\mathrm{obs}}$ using non-committing historical rollouts
\State Replay the inferred environment to reconstruct $\widehat{\bm{s}}_{t_b}$
\State Construct $\widehat{\bm{\omega}}_{t_b}$ and store $\widehat{\sigma}_{t_b}=\operatorname{Snapshot}(\widehat{\bm{\omega}}_{t_b})$

\State Predict the withheld future from a fork of $\widehat{\sigma}_{t_b}$

\For{each prescribed counterfactual Action}
    \State Fork $\widehat{\sigma}_{t_b}$ and evaluate the corresponding future
\EndFor

\State Optimize the first-stage engineering plan using forked physical rollouts
\State Execute the selected Action over $[t_b,t_u]$
\State Acquire observations $\bm{y}_{t_b:t_u}^{\mathrm{obs}}$

\State Re-infer $\widehat{\bm{\theta}}_{t_u}$ using all available observations and executed Actions
\State Replay the complete Action history to reconstruct $\widehat{\bm{s}}_{t_u}$
\State Construct $\widehat{\bm{\omega}}_{t_u}$ and store the updated snapshot $\widehat{\sigma}_{t_u}$

\State Construct the local environment-uncertainty set $\Theta_u^{\mathrm{plan}}$

\For{each $T\in\mathcal{D}$ in ascending order}
    \State Determine the minimum $a\in\mathcal{A}_r$ feasible for all $\bm{\theta}\in\Theta_u^{\mathrm{plan}}$
    \If{a feasible intensity exists}
        \State Set $T_{\mathrm{rem}}^{*}=T$ and $a^{*}=a$
        \State \textbf{break}
    \EndIf
\EndFor

\State Validate the fixed recourse over the prescribed dense environment set

\end{algorithmic}
\end{algorithm}

Independent trial rollouts leave the parent snapshots unchanged.

\section{Numerical examples}
\label{sec:numerical}

\subsection{Error measures}
\label{subsec:error_measures}

The error measures used below are
\begin{equation}
\begin{aligned}
e_{L_2}
&=
\frac{
\left\|
\bm{p}^{\mathrm{num}}
-
\bm{p}^{\mathrm{ref}}
\right\|_2
}{
\left\|
\bm{p}^{\mathrm{ref}}
\right\|_2
},
&
e_{\infty}
&=
\frac{
\left\|
\bm{p}^{\mathrm{num}}
-
\bm{p}^{\mathrm{ref}}
\right\|_{\infty}
}{
\left\|
\bm{p}^{\mathrm{ref}}
\right\|_{\infty}
},
\\
r
&=
\frac{
\log(e_h/e_{h/2})
}{
\log 2
},
&
e_{c_v}
&=
\frac{
\left|
\widehat c_v-c_v^{\mathrm{true}}
\right|
}{
c_v^{\mathrm{true}}
},
\\
e_{\mathrm{state}}(t)
&=
\frac{\left\|\widehat{\bm{s}}_t-\bm{s}^{\mathrm{true}}_t\right\|_2}
{\left\|\bm{s}^{\mathrm{true}}_t\right\|_2},
&
e_{\mathrm{future}}(T)
&=
\frac{
\left\|
\widehat{\bm{s}}_{T}
-
\bm{s}^{\mathrm{true}}_{T}
\right\|_2
}{
\left\|
\bm{s}^{\mathrm{true}}_{T}
\right\|_2
}.
\end{aligned}
\label{eq:error_measures}
\end{equation}

For comparisons with the analytical degree of consolidation, $U$, absolute differences are reported. Level I uses the Terzaghi analytical solution as the reference. Later experiments use higher-resolution solutions of the same governing model to assess reconstruction and future-prediction errors.

\subsection{Level I: Canonical Terzaghi verification}
\label{subsec:terzaghi}

\begin{figure}[H]
\centering
\includegraphics[width=0.6\textwidth]{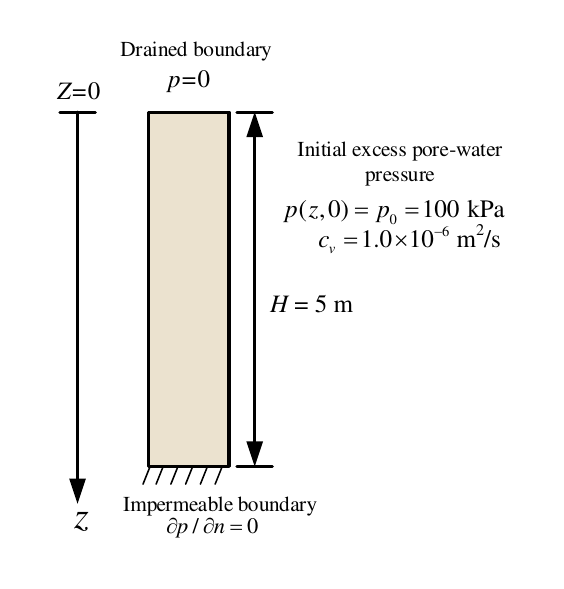}
\caption{\textbf{One-dimensional Terzaghi benchmark.} The saturated layer drains through its upper surface; the bottom is impermeable.}
\label{fig:terzaghi_schematic}
\end{figure}

The one-dimensional Terzaghi problem provides an initial check of the physical transition and its mixed boundary conditions. The saturated layer is $H=5~\mathrm{m}$ thick, with a drained upper surface, an impermeable bottom, initial excess pore pressure $p_0=100~\mathrm{kPa}$, and consolidation coefficient $c_v=1.0\times10^{-6}~\mathrm{m^2/s}$. The vertical coordinate $z$ is measured downward from the drained surface ($z=0$), so the impermeable bottom is at $z=H$. Fig.~\ref{fig:terzaghi_schematic} illustrates the geometry and drainage conditions.

For the present single-drainage condition, the time factor is $T_v=c_vt/H^2$. The analytical excess pore-pressure field and average degree of consolidation are \cite{Terzaghi1943,terzaghi1996soil}
\begin{equation}
\frac{p(z,t)}{p_0}
=
\sum_{m=0}^{\infty}
\frac{4}{(2m+1)\pi}
\sin\left[
\frac{(2m+1)\pi z}{2H}
\right]
\exp\left[
-\frac{(2m+1)^2\pi^2}{4}T_v
\right],
\label{eq:terzaghi_analytical}
\end{equation}
and
\begin{equation}
U_{\mathrm{ana}}(T_v)
=
1-\frac{8}{\pi^2}
\sum_{m=0}^{\infty}
\frac{1}{(2m+1)^2}
\exp\left[
-\frac{(2m+1)^2\pi^2}{4}T_v
\right].
\label{eq:terzaghi_U}
\end{equation}

\begin{figure}[H]
\centering
\includegraphics[width=\textwidth]{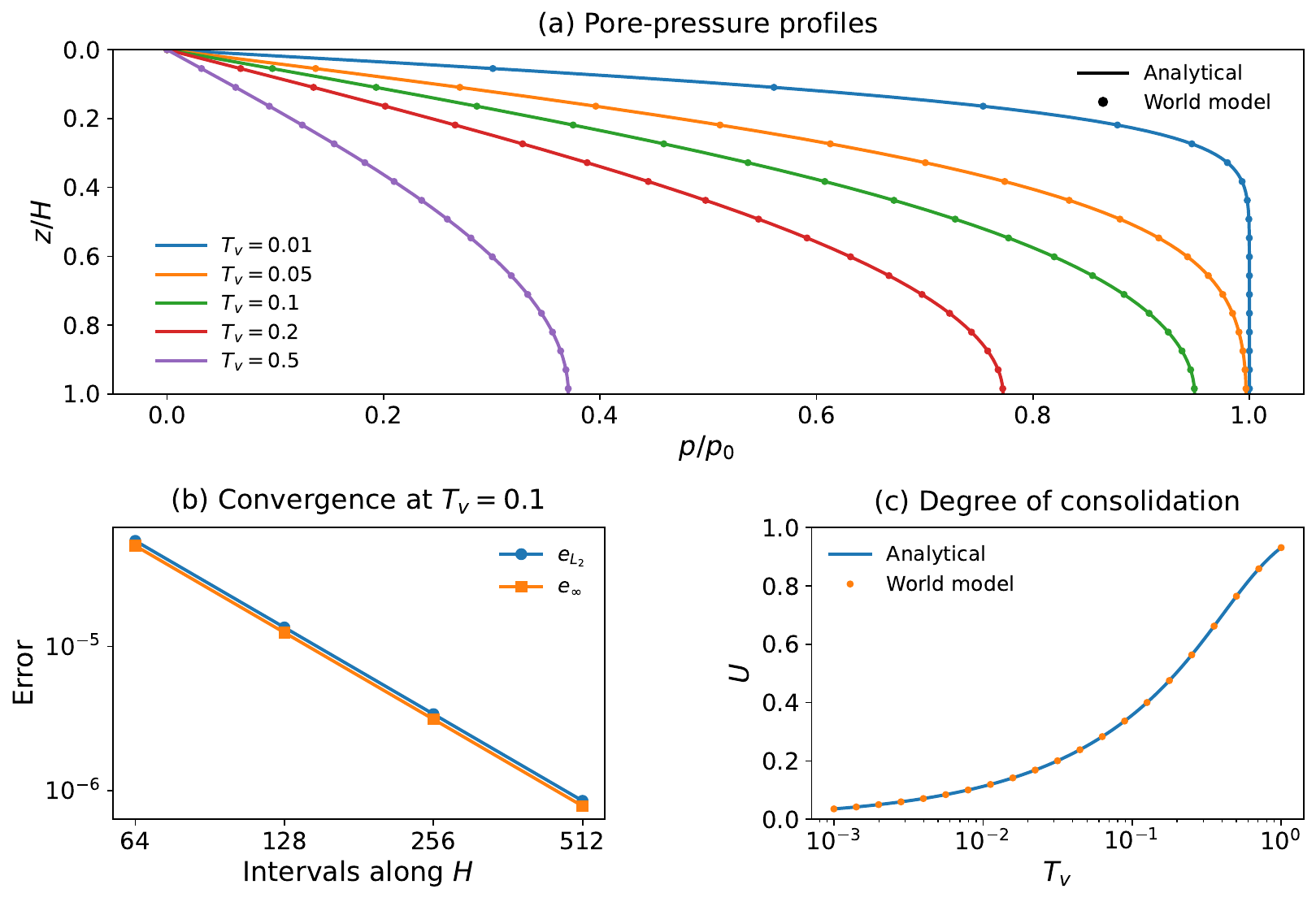}
\caption{\textbf{Terzaghi verification of the consolidation transition.} (a) Normalized excess pore-pressure profiles at $T_v=0.01$, $0.05$, $0.10$, $0.20$, and $0.50$. Solid lines denote the analytical solution and symbols denote the world-model results obtained with $N_z=512$ intervals. (b) Spatial convergence of $e_{L_2}$ and $e_{\infty}$ at $T_v=0.10$. (c) Average degree of consolidation over $10^{-3}\leq T_v\leq1$.}
\label{fig:terzaghi_validation}
\end{figure}

The drained--impermeable boundaries are imposed through the $4H$ periodic symmetry extension described in Section~\ref{subsec:physical_transition}. Spatial convergence is assessed with $N_z=64$, $128$, $256$, and $512$ intervals. The pressure profiles in Fig.~\ref{fig:terzaghi_validation}(a) agree closely with the analytical solution at $T_v=0.01$, $0.05$, $0.10$, $0.20$, and $0.50$, including the steep gradient near the drained surface at early times. At $T_v=0.10$, refinement from $N_z=64$ to $512$ reduces $e_{L_2}$ from $5.41\times10^{-5}$ to $8.48\times10^{-7}$ and $e_{\infty}$ from $4.99\times10^{-5}$ to $7.80\times10^{-7}$. Both observed convergence rates approach $2.0$.

The average degree of consolidation offers an additional integral comparison. Fig.~\ref{fig:terzaghi_validation}(c) shows close agreement over $10^{-3}\leq T_v\leq1$, with a maximum absolute difference of approximately $5.61\times10^{-6}$. At $T_v=0.10$, the numerical and analytical values are $0.356825$ and $0.356823$, respectively. Together with the field errors, these results verify the physical transition used in the subsequent experiments.

\begin{table}[H]
\centering
\caption{Spatial convergence of the Terzaghi consolidation benchmark at $T_v=0.10$.}
\label{tab:terzaghi_convergence}
\begin{tabular}{rrrrrr}
\toprule
$N_z$ & $\Delta z$ (m) & $e_{L_2}$ & Rate & $e_{\infty}$ & Rate \\
\midrule
64  & 0.0781 & $5.41\times10^{-5}$ & --   & $4.99\times10^{-5}$ & --   \\
128 & 0.0391 & $1.36\times10^{-5}$ & 2.00 & $1.25\times10^{-5}$ & 2.00 \\
256 & 0.0195 & $3.39\times10^{-6}$ & 2.00 & $3.12\times10^{-6}$ & 2.00 \\
512 & 0.0098 & $8.48\times10^{-7}$ & 2.00 & $7.80\times10^{-7}$ & 2.00 \\
\bottomrule
\end{tabular}
\end{table}

\subsection{Level II: Two-dimensional state propagation and boundary consistency}
\label{subsec:2d_consolidation}

\begin{figure}[H]
\centering
\includegraphics[width=0.85\textwidth]{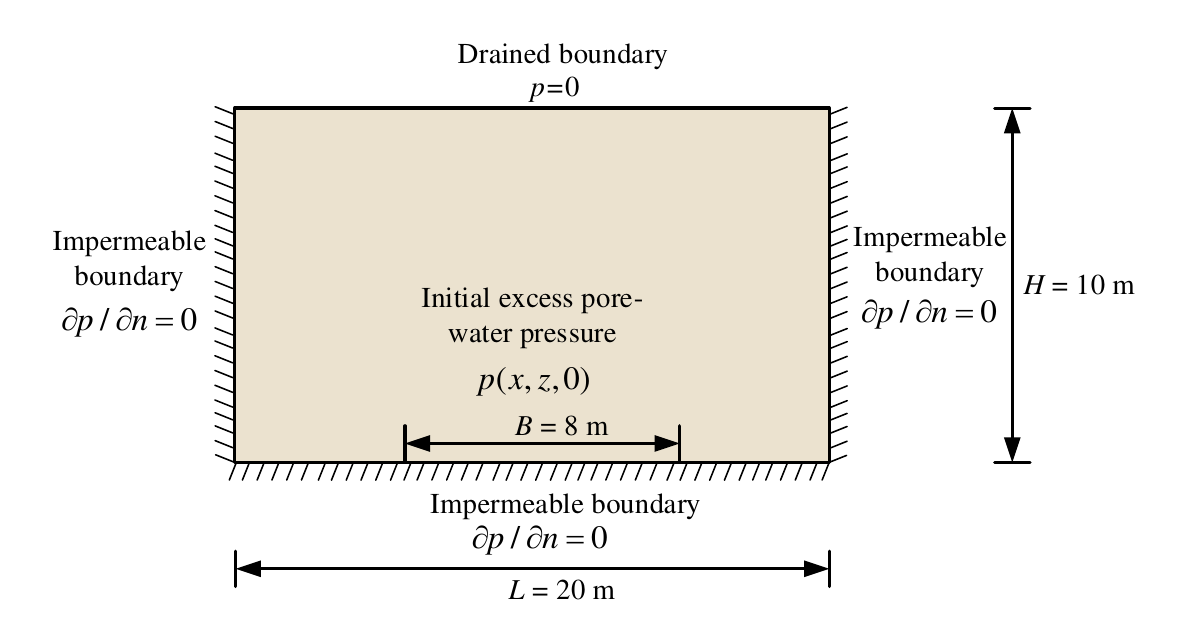}
\caption{\textbf{Two-dimensional consolidation domain and boundary conditions.} The initial excess pore pressure is nonuniform; only the upper boundary is drained.}
\label{fig:2d_consolidation_schematic}
\end{figure}

Level II considers a nonuniform initial pressure field in two dimensions. As shown in Fig.~\ref{fig:2d_consolidation_schematic}, a rectangular domain with $L=20~\mathrm{m}$ and $H=10~\mathrm{m}$ is considered, with $c_v=1.0\times10^{-6}~\mathrm{m^2/s}$ and $p_0=100~\mathrm{kPa}$. As in Level I, $z=0$ is the drained upper boundary and $z=H$ is the impermeable bottom; the side boundaries are also impermeable. The initial excess pore-pressure field is
\begin{equation}
p(x,z,0)
=
p_0
\exp\left[
-\left(
\frac{x-L/2}{B/2}
\right)^4
\right]
\sin\left(
\frac{\pi z}{2H}
\right),
\qquad
B=8~\mathrm{m}.
\label{eq:2d_initial_pressure}
\end{equation}

A grid of $256\times128$ intervals is used with the symmetry-extension treatment adopted in Level I.

\begin{figure}[H]
\centering
\includegraphics[width=\textwidth]{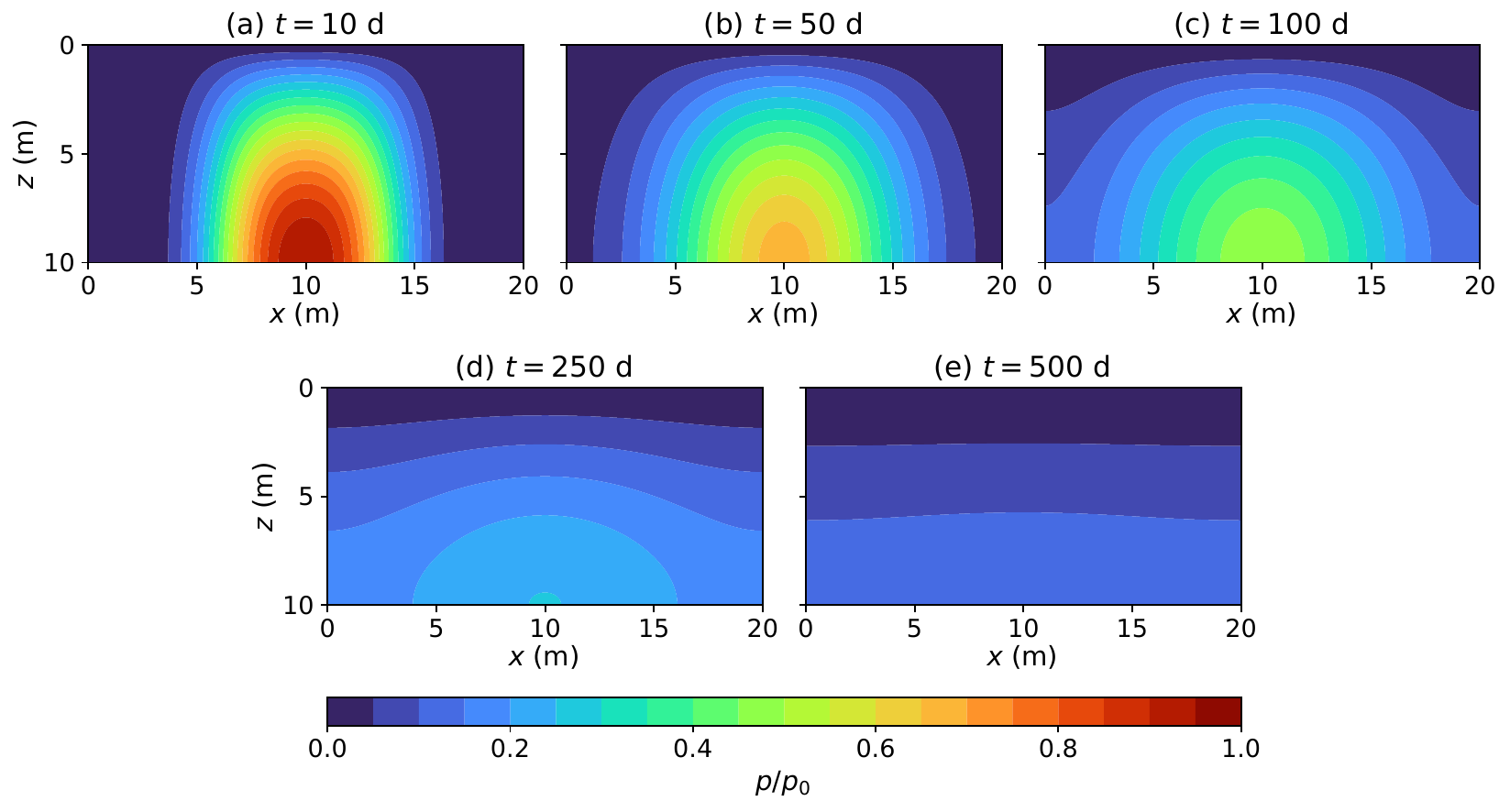}
\caption{\textbf{Evolution of the nonuniform two-dimensional pressure field.} Normalized excess pore-pressure fields, $p/p_0$, at $t=10$, $50$, $100$, $250$, and $500$ days. The upper boundary is drained, whereas the side and bottom boundaries are impermeable.}
\label{fig:2d_consolidation_fields}
\end{figure}

Fig.~\ref{fig:2d_consolidation_fields} presents the normalized pore-pressure fields at $t=10$, $50$, $100$, $250$, and $500$ days. The localized initial pressure dissipates through the drained surface while spreading laterally. Pressure persists longer near the impermeable bottom. The computed fields show no visible spurious oscillations.

\begin{figure}[H]
\centering
\includegraphics[width=0.62\textwidth]{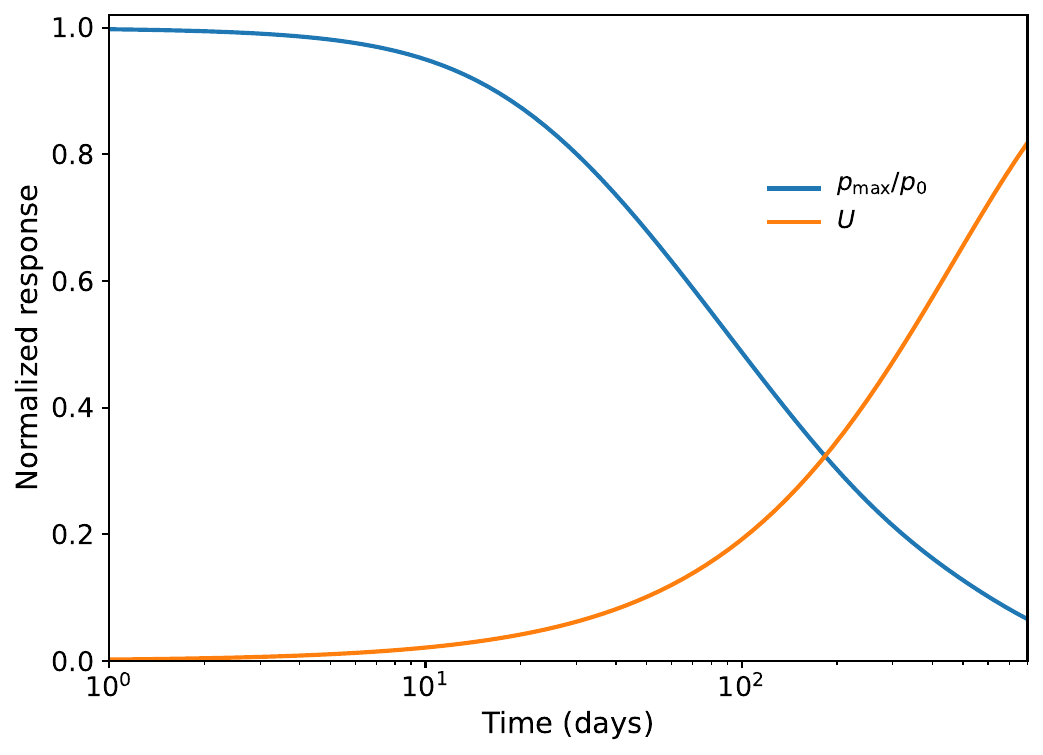}
\caption{\textbf{Global two-dimensional consolidation response.} Evolution of the maximum normalized excess pore pressure, $p_{\max}/p_0$, and the pressure-based average degree of consolidation, $U$.}
\label{fig:2d_consolidation_global_response}
\end{figure}

Fig.~\ref{fig:2d_consolidation_global_response} summarizes the global evolution. Between $10$ and $500$ days, $p_{\max}/p_0$ decreases monotonically from $0.9499$ to $0.1275$, while $U$ rises from $0.021$ to $0.656$. These measures are consistent with the pressure-field evolution shown in Fig.~\ref{fig:2d_consolidation_fields}.

The two-dimensional example verifies the transition to a nonuniform pressure field under mixed hydraulic boundaries. The following experiments use sparse observations to infer an unknown consolidation coefficient and reconstruct the corresponding distributed state.

\subsection{Level III: Partially observed world reconstruction and withheld future prediction}
\label{subsec:sparse_inverse}

Level III examines whether sparse measurements suffice to estimate the consolidation coefficient and predict pressure fields beyond the observation period. The hidden reference coefficient is $c_v^{\mathrm{true}}=1.00\times10^{-6}~\mathrm{m^2/s}$, and the initial estimate is $4.00\times10^{-7}~\mathrm{m^2/s}$. The five normalized sensor positions $(x/L,z/H)$ are $(3/16,1/4)$, $(7/16,5/16)$, $(11/16,3/16)$, $(5/16,11/16)$, and $(13/16,9/16)$. Measurements are collected at $20$, $50$, $80$, $120$, and $160$ days. Reference states and observations after the decision time $t_b=160~\mathrm{d}$ are reserved for validation.

The coefficient is inferred by minimizing Eq.~\eqref{eq:environment_inverse}, with observation residuals normalized by $p_0$. Optimization is performed in the logarithmic parameter coordinate over $2.0\times10^{-7}\leq c_v\leq3.0\times10^{-6}~\mathrm{m^2/s}$ using bounded trust-region reflective least squares. A two-point finite-difference Jacobian, tolerances of $10^{-12}$, and a limit of 60 residual evaluations are used. The inverse and hidden reference worlds have $256\times128$ and $512\times256$ intervals, respectively. The state reconstructed at $160$ days is then propagated, without further observations, to $250$, $350$, and $500$ days.

\begin{figure}[H]
\centering
\includegraphics[width=0.92\textwidth]{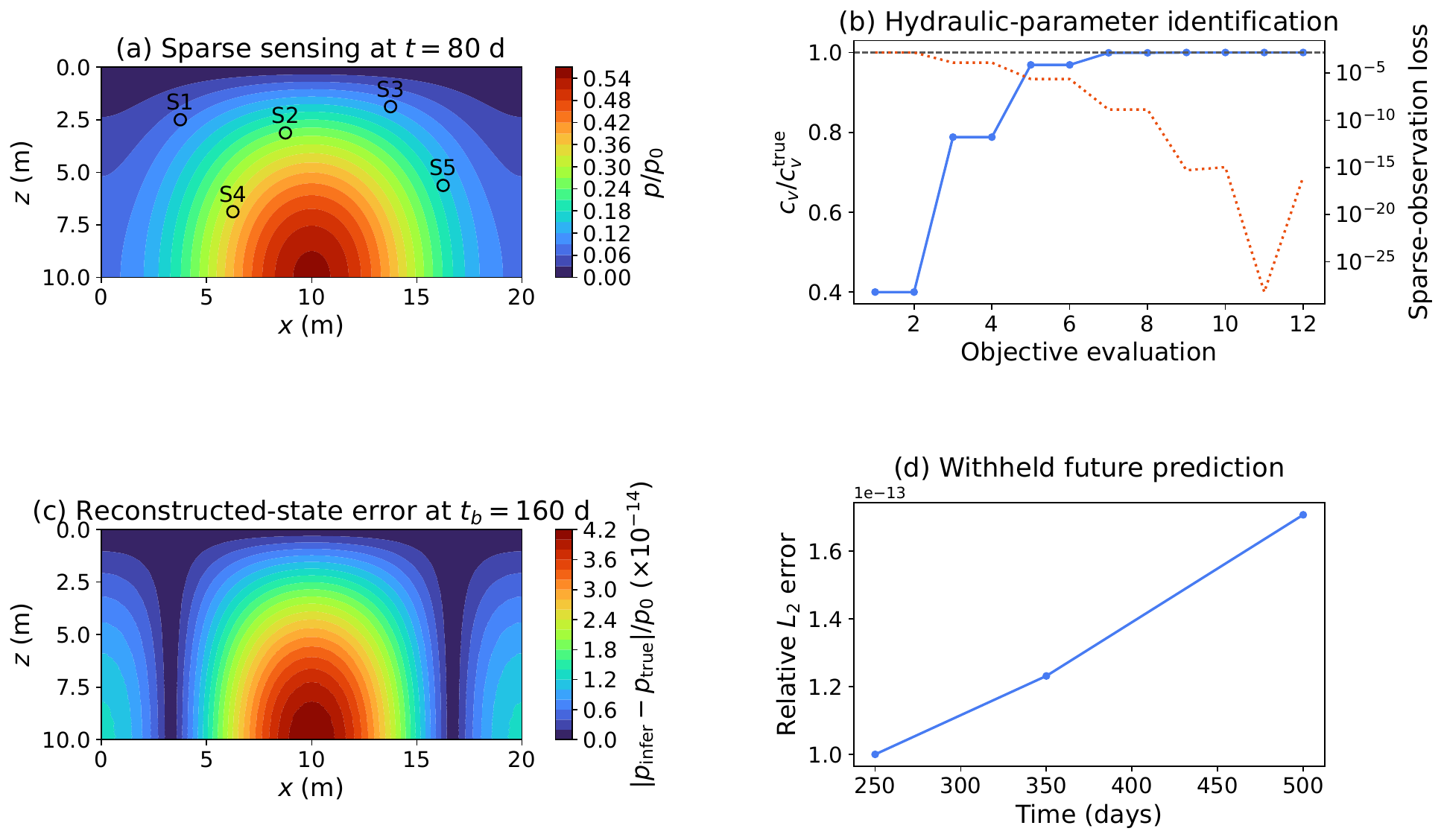}
\caption{\textbf{Noise-free reconstruction and withheld-future prediction.} (a) Sensor locations. (b) Inferred consolidation coefficient. (c) Normalized pointwise reconstruction error at $160$ days. (d) Relative $L_2$ prediction errors at $250$, $350$, and $500$ days.}
\label{fig:sparse_inverse_baseline}
\end{figure}

In the noise-free experiment, the relative coefficient error is $1.6\times10^{-13}$ and the state-reconstruction error at $160$ days is $8.9\times10^{-14}$. Withheld-future errors remain on the order of $10^{-13}$ through $500$ days (Fig.~\ref{fig:sparse_inverse_baseline}). This test establishes numerical consistency of the observation, inference, reconstruction, and prediction sequence under idealized synthetic conditions.

\begin{figure}[H]
\centering
\includegraphics[width=0.90\textwidth]{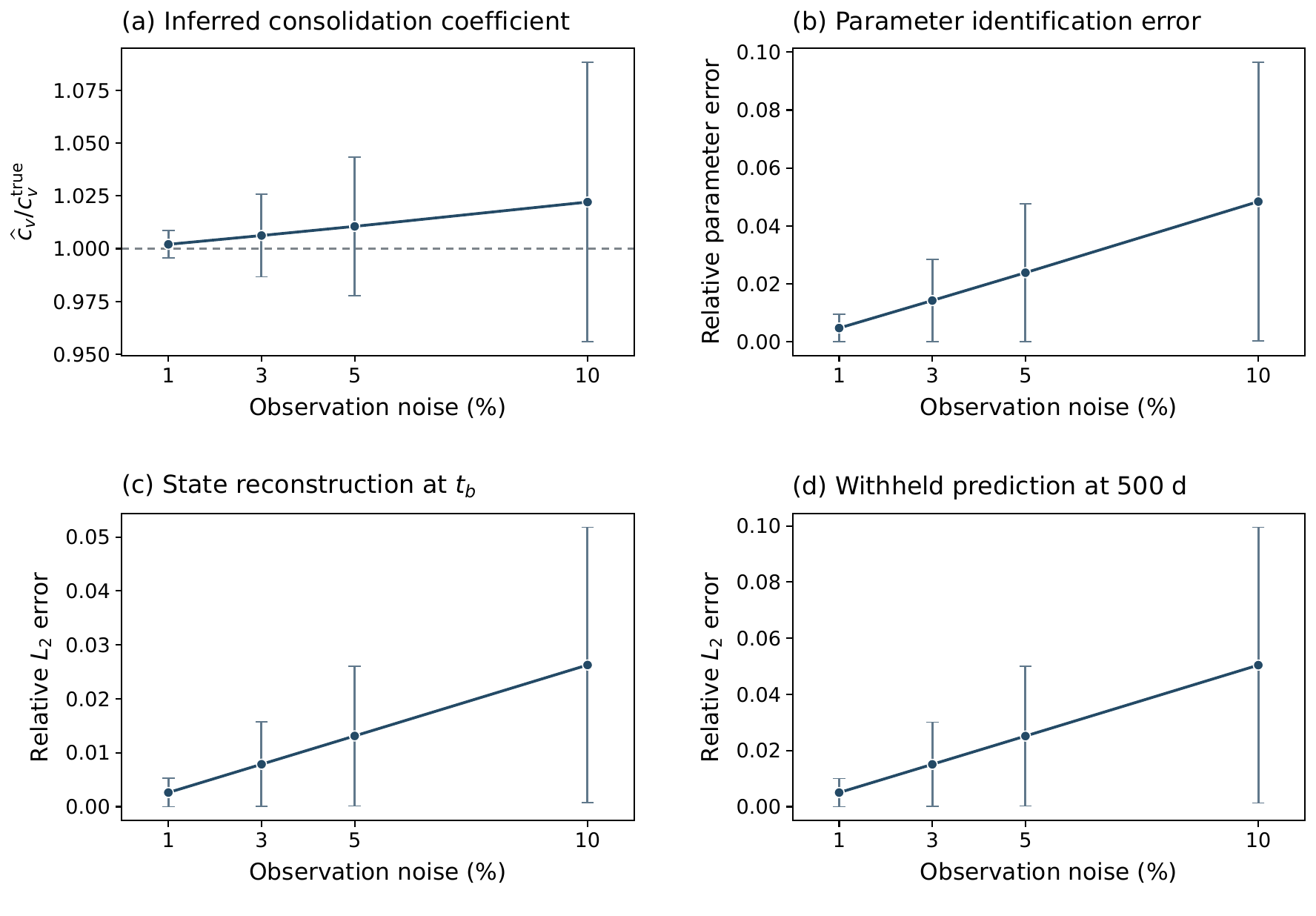}
\caption{\textbf{Effect of measurement noise on reconstruction and prediction.} Means and standard deviations over ten realizations. (a) Normalized inferred coefficient. (b) Coefficient error. (c) State-reconstruction error at $160$ days. (d) Prediction error at $500$ days.}
\label{fig:sparse_noise_robustness}
\end{figure}

Synthetic measurement noise is added according to
\begin{equation}
p^{\mathrm{obs}}
=
p^{\mathrm{true}}+\epsilon,
\qquad
\epsilon\sim\mathcal{N}(0,\sigma^2),
\qquad
\sigma
=
\alpha_{\mathrm{noise}}\,\mathrm{RMS}\!\left(p^{\mathrm{clean}}_{\mathrm{obs}}\right),
\label{eq:observation_noise}
\end{equation}
where $\alpha_{\mathrm{noise}}=0.01$, $0.03$, $0.05$, and $0.10$. As summarized in Fig.~\ref{fig:sparse_noise_robustness} and Tab.~\ref{tab:sparse_noise_robustness}, increasing the noise level from $1\%$ to $10\%$ raises the mean coefficient error from $0.47\%$ to $4.84\%$, the state-reconstruction error from $0.26\%$ to $2.63\%$, and the $500$-day prediction error from $0.50\%$ to $5.04\%$.

\begin{table}[H]
\centering
\caption{Reconstruction and prediction errors under measurement noise, averaged over ten realizations.}
\label{tab:sparse_noise_robustness}
\begin{tabular}{ccccc}
\toprule
Noise &
$\widehat c_v/c_v^{\mathrm{true}}$ &
$e_{c_v}$ (\%) &
$e_{\mathrm{state}}(160~\mathrm{d})$ (\%) &
$e_{\mathrm{future}}(500~\mathrm{d})$ (\%) \\
\midrule
1\%  & 1.002 & 0.47 & 0.26 & 0.50 \\
3\%  & 1.006 & 1.42 & 0.79 & 1.51 \\
5\%  & 1.011 & 2.38 & 1.31 & 2.52 \\
10\% & 1.022 & 4.84 & 2.63 & 5.04 \\
\bottomrule
\end{tabular}
\end{table}

Sensor-number and layout sensitivity are assessed separately at $\alpha_{\mathrm{noise}}=0.10$, using $\sigma=2.144~\mathrm{kPa}$ and 20 paired noise realizations for each configuration. The nested sensor sets are $\{S_1,S_5\}$, $\{S_1,S_5,S_2\}$, $\{S_1,S_5,S_2,S_4\}$, and $\{S_1,S_5,S_2,S_4,S_3\}$. Three five-sensor layouts are also tested: distributed, shallow-only ($z/H=1/4$), and central-clustered. These realizations are independent of the preceding noise-level experiment.

\begin{figure}[H]
\centering
\includegraphics[width=0.92\textwidth]{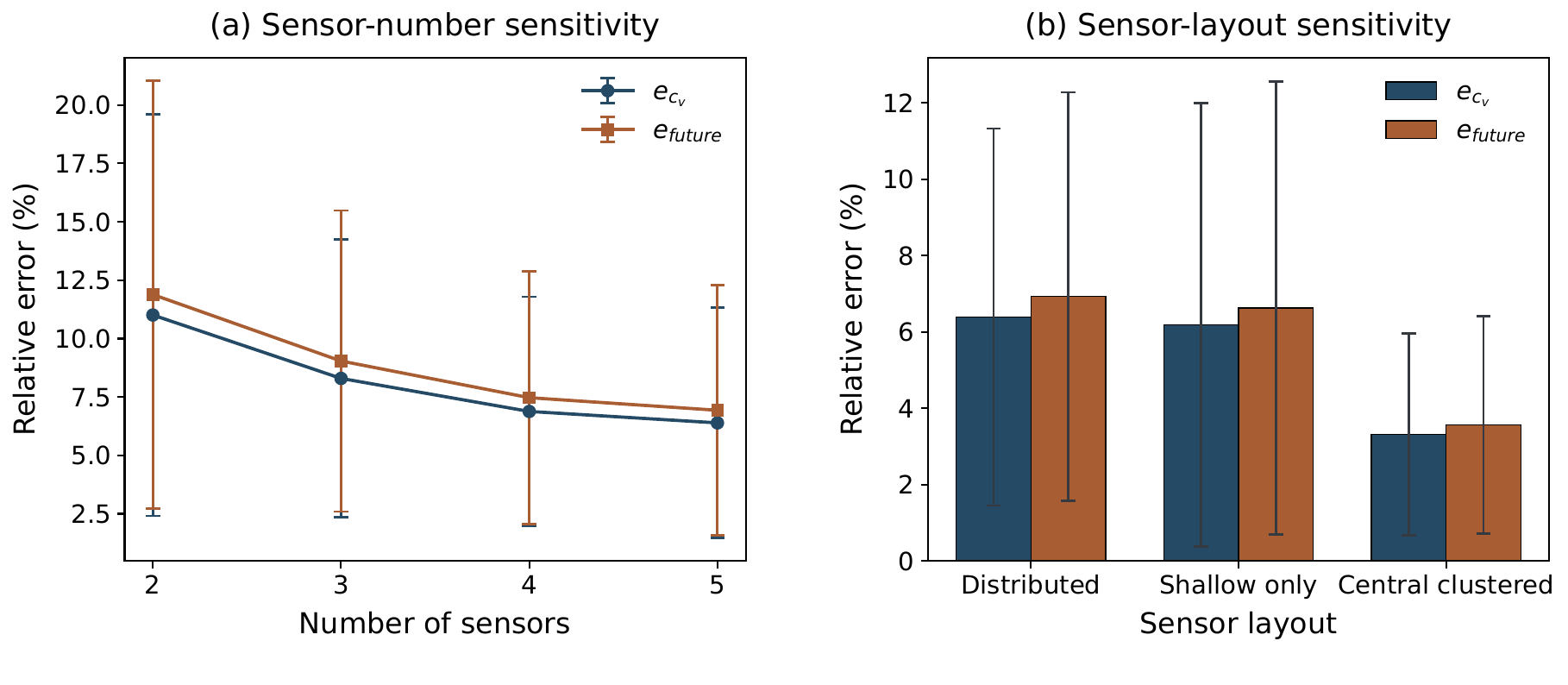}
\caption{\textbf{Sensitivity to sensor number and spatial layout at $10\%$ noise.} Means and standard deviations over 20 paired realizations. (a) Nested two- to five-sensor configurations. (b) Distributed, shallow-only, and central-clustered five-sensor layouts.}
\label{fig:sparse_sensor_sensitivity}
\end{figure}

Increasing the number of sensors from two to five lowers the mean coefficient error from $11.0\%$ to $6.4\%$ and the $500$-day prediction error from $11.9\%$ to $6.9\%$. Among the five-sensor layouts tested, central clustering gives the lowest mean errors, $3.3\%$ and $3.6\%$, respectively (Fig.~\ref{fig:sparse_sensor_sensitivity} and Tab.~\ref{tab:sparse_sensor_sensitivity}). Thus, the information provided by a sensor arrangement depends on placement as well as sensor count. The state reconstructed at $160$ days is used in the intervention experiments that follow.

\begin{table}[H]
\centering
\caption{Sensor-number and layout sensitivity at $10\%$ measurement noise. Values are mean $\pm$ standard deviation over 20 realizations.}
\label{tab:sparse_sensor_sensitivity}
\small
\begin{tabular}{lcccc}
\toprule
Configuration &
$N_s$ &
$e_{c_v}$ (\%) &
$e_{\mathrm{state}}(160~\mathrm{d})$ (\%) &
$e_{\mathrm{future}}(500~\mathrm{d})$ (\%) \\
\midrule
2 sensors & 2 & $11.0\pm8.6$ & $6.2\pm4.8$ & $11.9\pm9.2$ \\
3 sensors & 3 & $8.3\pm5.9$  & $4.7\pm3.4$ & $9.0\pm6.5$ \\
4 sensors & 4 & $6.9\pm4.9$  & $3.9\pm2.9$ & $7.5\pm5.4$ \\
5 sensors & 5 & $6.4\pm4.9$  & $3.6\pm2.8$ & $6.9\pm5.4$ \\
\midrule
Distributed       & 5 & $6.4\pm4.9$ & $3.6\pm2.8$ & $6.9\pm5.4$ \\
Shallow-only      & 5 & $6.2\pm5.8$ & $3.5\pm3.1$ & $6.6\pm5.9$ \\
Central-clustered & 5 & $3.3\pm2.7$ & $1.9\pm1.5$ & $3.6\pm2.9$ \\
\bottomrule
\end{tabular}
\end{table}

\subsection{Level IV: Counterfactual drainage intervention}
\label{subsec:counterfactual_branching}

Level IV tests the use of a stored reconstructed state for evaluating alternative interventions. The world at $t_b=160~\mathrm{d}$ is saved as a snapshot and forked into three branches: continuation without additional drainage, one drain, and two drains. Drainage operates over $160$--$280~\mathrm{d}$ at $0.08~\mathrm{kPa/day}$ per drain, with characteristic width $w_d/L=0.08$. The single drain is centred at $x/L=0.50$; the pair is centred at $x/L=0.35$ and $0.65$.

\begin{figure}[H]
\centering
\includegraphics[width=\textwidth]{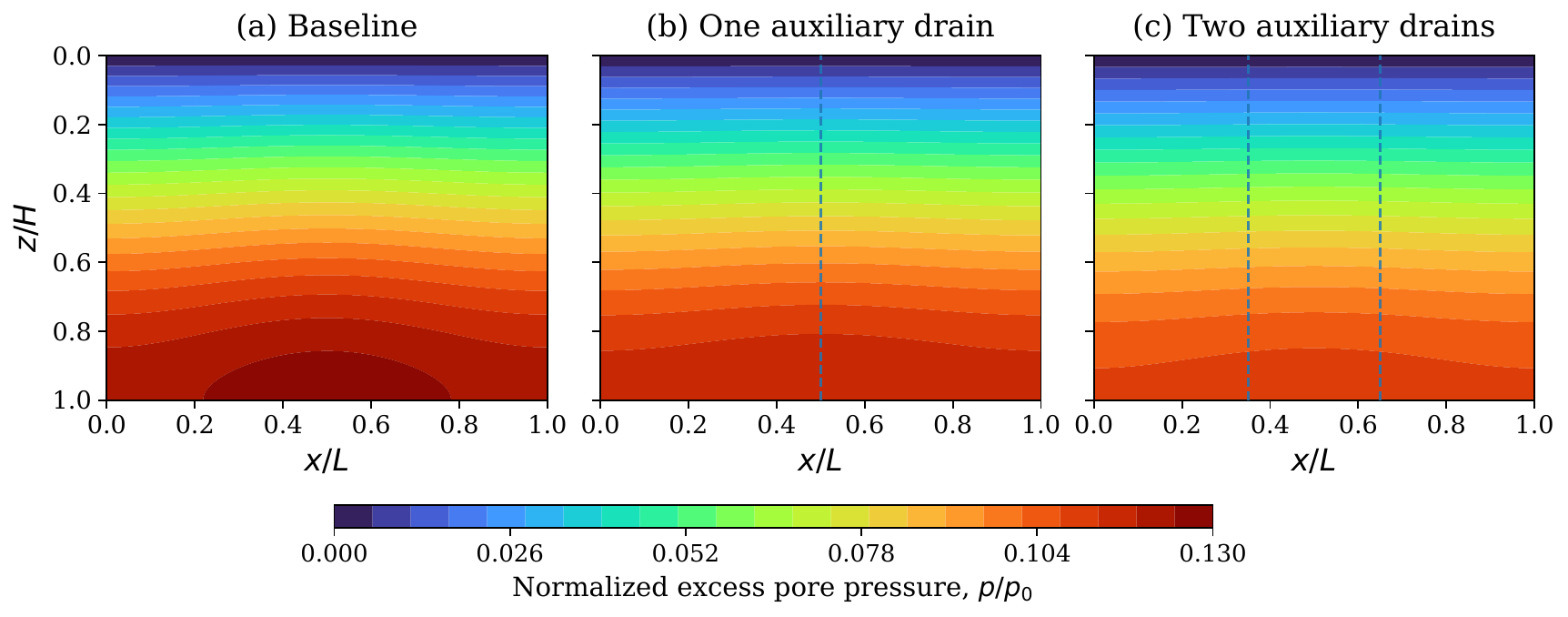}
\caption{\textbf{Counterfactual drainage futures generated from a common reconstructed state at $t_b=160$ d.} Normalized excess pore-pressure fields at $500$ days for the uncontrolled, one-drain, and two-drain branches. All branches originate from the same stored physical present and differ only through their post-branch drainage Actions.}
\label{fig:consolidation_counterfactual_fields}
\end{figure}

Each branch starts with the same inferred coefficient, pressure field, physical time, and intervention history; only its subsequent drainage Action differs. The resulting pressure fields at $500$ days are compared in Fig.~\ref{fig:consolidation_counterfactual_fields}. The two-drain branch leaves the least residual pressure, followed by the one-drain and no-additional-drainage branches.

\begin{figure}[H]
\centering
\includegraphics[width=\textwidth]{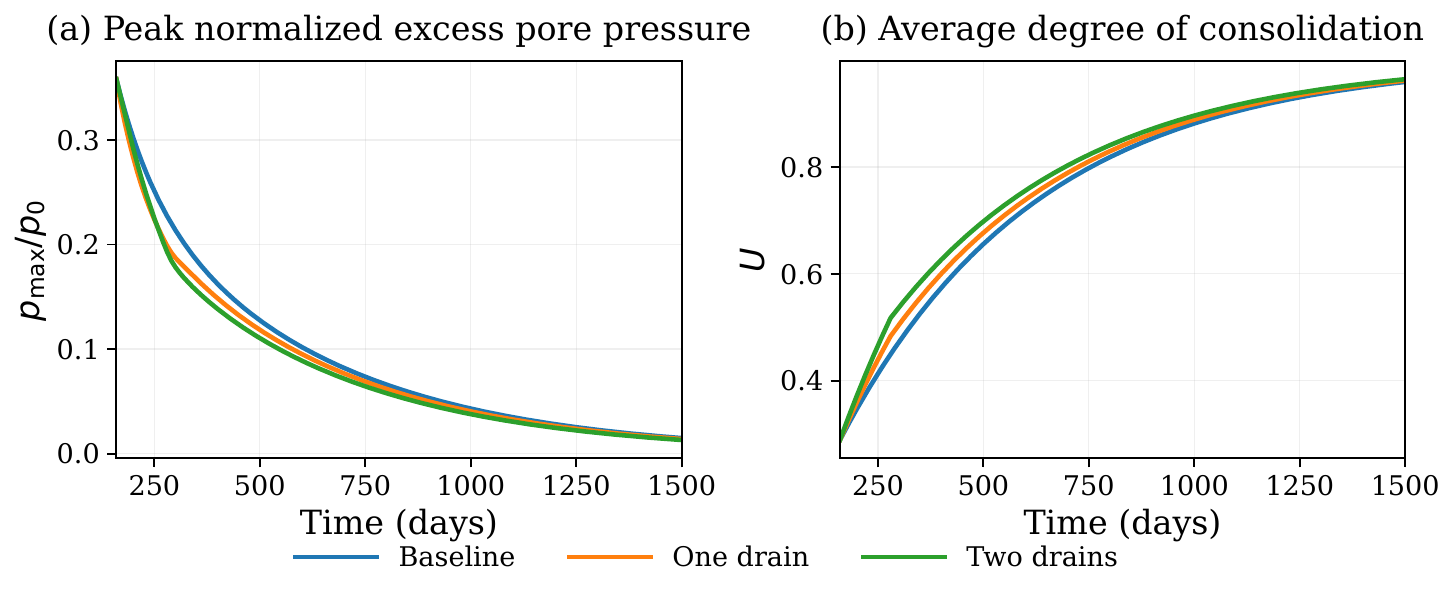}
\caption{\textbf{Consolidation trajectories for branches from the $160$-day snapshot.} (a) Maximum normalized excess pore pressure. (b) Average degree of consolidation. The trajectories share an identical pre-branch physical history.}
\label{fig:consolidation_counterfactual_response}
\end{figure}

Fig.~\ref{fig:consolidation_counterfactual_response} and Tab.~\ref{tab:counterfactual_branching} report the corresponding responses. Following intervention, $U^{(0)}<U^{(1)}<U^{(2)}$, and both drainage branches reduce the peak residual pressure relative to baseline. At $500$ days, $U$ is $0.656$, $0.677$, and $0.698$ for the baseline, one-drain, and two-drain branches, respectively; the corresponding values of $p_{\max}/p_0$ are $0.1275$, $0.1184$, and $0.1105$. For the $80\%$ and $90\%$ consolidation-time comparisons, the branches are propagated beyond the $500$-day field-comparison horizon, with drainage switched off after day $280$. The times to reach $90\%$ average consolidation, $t_{90}$, are $1080.1$, $1050.3$, and $1018.5$ days. Thus, one and two drains shorten $t_{90}$ by $29.8$ and $61.6$ days, respectively.

\begin{table}[H]
\centering
\caption{Counterfactual consolidation outcomes under prescribed drainage interventions.}
\label{tab:counterfactual_branching}
\small
\begin{tabular}{lccccc}
\toprule
Branch &
$U(500~\mathrm{d})$ &
$p_{\max}/p_0$ at 500 d &
$t_{80}$ (d) &
$t_{90}$ (d) &
$\Delta t_{90}$ (d) \\
\midrule
Baseline   & 0.656 & 0.1275 & 755.0 & 1080.1 & --   \\
One drain  & 0.677 & 0.1184 & 725.2 & 1050.3 & 29.8 \\
Two drains & 0.698 & 0.1105 & 693.4 & 1018.5 & 61.6 \\
\bottomrule
\end{tabular}

\vspace{2pt}
\parbox{\linewidth}{\footnotesize\raggedright
\textit{Note:} $t_{80}$ and $t_{90}$ denote the times required to reach 80\% and 90\% average consolidation, respectively.\par}
\end{table}

No change in the stored parent state or physical time is detected after branch execution. The prescribed two-drain case comes close to, but does not meet, the terminal targets used in Level V, motivating optimization of the drainage configuration.

\subsection{Level V: Goal-directed counterfactual planning}
\label{subsec:goal_directed_planning}

Level V treats the drainage configuration as a decision variable. From the stored snapshot $\widehat{\sigma}_{160}$, each candidate plan is evaluated through an independent physical rollout to $T=500~\mathrm{d}$. The aim is to minimize generalized engineering cost subject to terminal consolidation and peak-pressure targets, together with a lower bound on pressure throughout the prediction horizon:
\begin{equation}
\begin{aligned}
\pi^{*}
&=
\arg\min_{\pi\in\Pi} C^{*}(\pi),\\
\mathrm{s.t.}\quad
&U(500~\mathrm{d})\geq0.70,\qquad
\frac{p_{\max}(500~\mathrm{d})}{p_0}\leq0.11,\\
&\min_{\substack{t\in[t_b,T]\\ \bm{x}\in\Omega}}
\frac{p(\bm{x},t)}{p_0}
\geq-\varepsilon_p ,
\end{aligned}
\label{eq:planning_problem}
\end{equation}
where $\varepsilon_p=10^{-4}$. The dimensionless generalized cost is
\begin{equation}
C^{*}(\pi)
=
\alpha N_d
+
\beta
\frac{T_d}{T_{\mathrm{ref}}}
\sum_{j=1}^{N_d}
\left(
\frac{a_j}{a_{\mathrm{ref}}}
\right)^q,
\quad
a_{\mathrm{ref}}=0.16~\mathrm{kPa/day},
\quad
T_{\mathrm{ref}}=120~\mathrm{d},
\label{eq:planning_cost}
\end{equation}
with $\alpha=0.25$, $\beta=1$, and $q=2$. The convex intensity penalty is illustrative; it is not a calibrated monetary or pumping-energy cost.

Two drainage families are optimized. For one drain, $0.25\leq x_d/L\leq0.75$ and $0.02\leq a_d\leq0.20~\mathrm{kPa/day}$. For two symmetrically placed drains, $x_d/L=0.5\pm\delta$, where $0.05\leq\delta\leq0.30$, and each intensity satisfies $0.02\leq a_d\leq0.14~\mathrm{kPa/day}$. Both use $T_d=120~\mathrm{d}$ and $w_d/L=0.08$. SLSQP \cite{kraft1988software} performs the outer constrained optimization; objective and constraint values are obtained from physical rollouts of independent world forks. Multistart optimization uses a $20~\mathrm{d}$ rollout interval, up to 80 iterations, and $\mathrm{ftol}=10^{-8}$. Solutions are checked and, if needed, refined at a $10~\mathrm{d}$ interval with up to 40 additional iterations.

The verified solutions are listed in Tab.~\ref{tab:goal_directed_planning}. Without additional drainage, the $500$-day response is $U=0.656$ and $p_{\max}/p_0=0.1275$; both optimized families satisfy the terminal targets. The one-drain optimum is located at $x_d/L=0.506$, with $a_d=0.1676~\mathrm{kPa/day}$. For two drains, the positions are $x_d/L=0.40$ and $0.60$, each operating at $a_d=0.0838~\mathrm{kPa/day}$. Both designs reach $U\approx0.700$, and their respective peak pressures are $0.1095$ and $0.1090$ times $p_0$. Minimum computed pressures remain at numerical roundoff levels, within the admissibility tolerance.

\begin{table}[H]
\centering
\caption{Verified goal-directed drainage plans at $T=500~\mathrm{d}$.}
\label{tab:goal_directed_planning}
\small
\setlength{\tabcolsep}{4pt}
\resizebox{\linewidth}{!}{%
\begin{tabular}{lccccccc}
\toprule
Plan &
$x_d/L$ &
$a_d$ (kPa/day) &
$U$ &
$p_{\max}/p_0$ &
$\min p/p_0$ &
$E$ (kPa) &
$C^{*}$ \\
\midrule
Baseline &
-- & -- & 0.656 & 0.1275 &
$\approx 0$ & -- & -- \\
One drain &
0.506 & 0.1676 & 0.700 & 0.1095 &
$\approx 0$ & 20.11 & 1.347 \\
Two drains &
$0.40,\;0.60$ & 0.0838 & 0.700 & 0.1090 &
$\approx 0$ & 20.11 & 1.049 \\
\bottomrule
\end{tabular}%
}

\vspace{2pt}
\parbox{\linewidth}{\footnotesize\raggedright
\textit{Note:} $E=N_da_dT_d$ denotes the total linear intervention effort. Minimum pressures are at numerical roundoff levels. Snapshot integrity after planning: parent-state drift $=0$; parent-time drift $=0$.\par}
\end{table}

\begin{figure}[H]
\centering
\includegraphics[width=\textwidth]{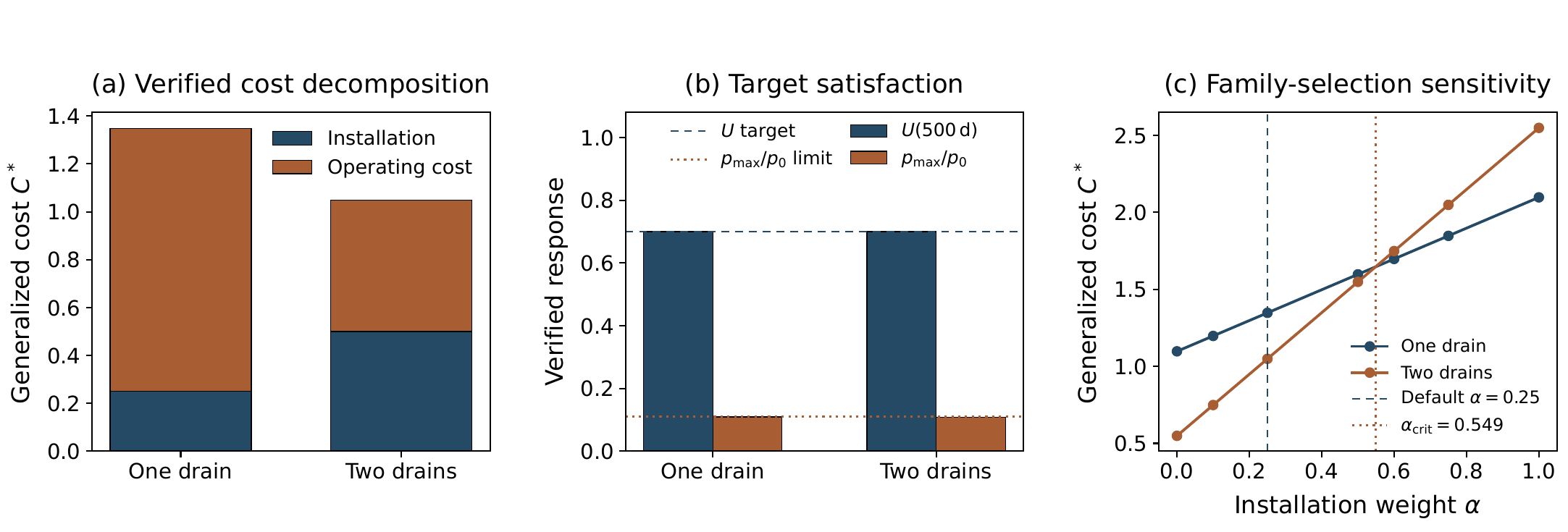}
\caption{\textbf{Constrained drainage planning from the $160$-day snapshot.} (a) Generalized-cost decomposition of the optimized one- and two-drain families. (b) Verified terminal responses relative to the prescribed consolidation and peak-pressure targets. (c) Sensitivity of generalized cost to the installation weight $\alpha$, with a crossover at $\alpha_{\mathrm{crit}}\simeq0.549$.}
\label{fig:consolidation_goal_directed_planning}
\end{figure}

Fig.~\ref{fig:consolidation_goal_directed_planning} compares generalized cost, terminal responses, and installation-weight sensitivity. The total linear intervention effort is approximately $E=20.11~\mathrm{kPa}$ for either design, but the convex intensity penalty favors splitting the effort between two drains. The two-drain cost is $1.049$, compared with $1.347$ for one drain, a reduction of approximately $22.2\%$. The preferred family changes at $\alpha_{\mathrm{crit}}\approx0.549$: two drains are less costly below this installation weight, and one drain above it, under the assumed cost model.

Both optimized designs satisfy the prescribed terminal constraints, but their relative cost depends on the chosen installation and operating penalties. This comparison illustrates the use of identical reconstructed initial conditions for constrained intervention selection; the $22.2\%$ cost advantage is specific to the adopted generalized cost model.

\subsection{Level VI: Closed-loop world updating and uncertainty-aware adaptive replanning}
\label{subsec:closed_loop_replanning}

Level V optimizes a single intervention plan at the decision time. Level VI examines whether that plan can be revised after partial execution as new measurements become available. Observations at $20$, $50$, $80$, $120$, and $160$ days determine the initial reconstructed world at $t_b=160~\mathrm{d}$. A drainage plan is then selected and partially executed. Measurements at $180$, $200$, and $220$ days are added to the inference problem, and the executed Action history is replayed to reconstruct the state at $220$ days. This experiment uses one representative realization with $10\%$ measurement noise; the initial plan is reoptimized for that noisy estimate rather than reused from Level V.

At day $160$, the coefficient estimate is $\widehat c_v^{160}=1.1322\times10^{-6}~\mathrm{m^2/s}$. At day $220$, it becomes $\widehat c_v^{220}=1.0173\times10^{-6}~\mathrm{m^2/s}$. The relative coefficient error falls from $13.22\%$ to $1.73\%$. At the update time $t_u=220~\mathrm{d}$, the state-reconstruction error decreases from $7.37\%$ using the pre-update parameter estimate to $1.03\%$ after re-estimation. An approximate local $95\%$ interval based on the least-squares Jacobian with respect to $x$ is $c_v\in[0.9307,\,1.1120]\times10^{-6}~\mathrm{m^2/s}$. It is used as a local planning uncertainty set, not as a Bayesian posterior.

The installed drain location is kept fixed during replanning; only the remaining operating intensity and duration can change. The original remaining duration is checked first, followed, if necessary, by extensions in $20$-day increments. The shortest feasible duration is selected before minimizing intensity. Generalized cost is reported but does not enter this lexicographic selection rule.

The initial plan based on noisy observations installs one drain at $x_d/L=0.50$ with $a_d=0.020~\mathrm{kPa/day}$. Continuing this plan without updating gives $U(500~\mathrm{d})=0.661$ and $p_{\max}/p_0=0.1253$ in the hidden reference world, violating both terminal targets. Point-estimate replanning raises the intensity to $0.1874~\mathrm{kPa/day}$ for $80$ remaining days. The updated planning world predicts $U\approx0.700$ and $p_{\max}/p_0\approx0.1096$, but independent reference evaluation gives $U=0.694$ and $p_{\max}/p_0=0.1117$. Both terminal constraints are therefore still violated.

Uncertainty-aware replanning evaluates each candidate at the lower, central, and upper values of the local coefficient interval. The shortest duration for which one intensity is feasible in all three planning environments is $200$ days, with $a_d=0.1985~\mathrm{kPa/day}$. The worst predicted terminal values are $U=0.744$ and $p_{\max}/p_0\approx0.1100$. Without further optimization, this Action is tested at 21 logarithmically spaced coefficient values across the interval. Each validation run begins from the initial state and replays the same executed Action history. All 21 sampled environments satisfy the terminal constraints and the pathwise non-negative-pressure tolerance. The lower-bound environment produces the limiting terminal response.

\begin{figure}[H]
\centering
\includegraphics[width=\textwidth]{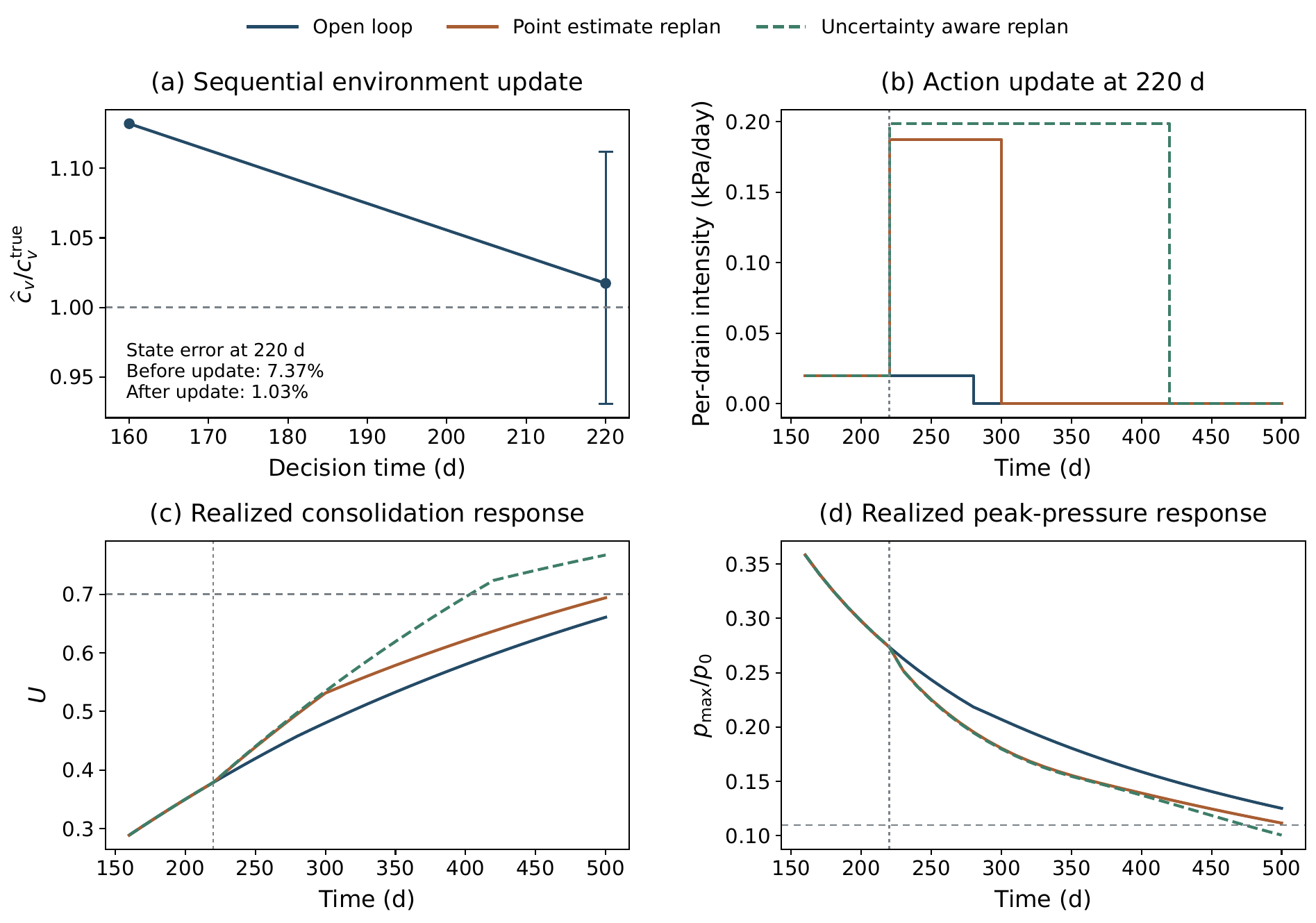}
\caption{\textbf{Closed-loop updating and uncertainty-aware drainage replanning.}
(a) Updated consolidation coefficient and state-reconstruction error, with the local $95\%$ uncertainty interval.
(b) Open-loop, point-estimate, and uncertainty-aware Action schedules.
(c) Realized degree of consolidation.
(d) Realized maximum normalized excess pore pressure.
Responses in (c) and (d) are evaluated in the independently discretized hidden reference world; dashed lines indicate the terminal targets.}
\label{fig:closed_loop_replanning}
\end{figure}

Applying the uncertainty-aware Action to the independently discretized hidden reference world gives $U(500~\mathrm{d})=0.767$ and $p_{\max}(500~\mathrm{d})/p_0=0.1006$, satisfying both terminal targets. Fig.~\ref{fig:closed_loop_replanning} shows the updating process, operating schedules, and reference-world responses; Tab.~\ref{tab:closed_loop_replanning} compares the three policies.

\begin{table}[H]
\centering
\caption{Sequential world updating and realized outcomes of three drainage policies.}
\label{tab:closed_loop_replanning}
\small
\setlength{\tabcolsep}{4pt}
\begin{tabular}{p{0.34\textwidth}ccc}
\toprule
Quantity &
Open-loop &
\makecell{Point-estimate\\closed-loop} &
\makecell{Uncertainty-aware\\closed-loop} \\
\midrule
$\widehat c_v^{160}$ ($10^{-6}$ m$^2$/s) &
1.1322 & 1.1322 & 1.1322 \\

$\widehat c_v^{220}$ ($10^{-6}$ m$^2$/s) &
-- & 1.0173 & 1.0173 \\

Post-update intensity (kPa/day) &
0.0200 & 0.1874 & 0.1985 \\

Post-update duration (d) &
60 & 80 & 200 \\

$U(500~\mathrm{d})$ &
0.661 & 0.694 & 0.767 \\

$p_{\max}(500~\mathrm{d})/p_0$ &
0.1253 & 0.1117 & 0.1006 \\

Meets both terminal targets &
No & No & Yes \\
\bottomrule
\end{tabular}
\end{table}

The closed-loop test shows why improved parameter and state estimates alone are insufficient for reliable planning. The point-estimate revision remains slightly infeasible in the reference world, whereas the more conservative uncertainty-aware Action meets the tested constraints after accounting for the executed intervention history.

\section{Discussion}
\label{sec:discussion}

\subsection{World reconstruction and predictive consistency}

Inverse analysis and monitoring-based updating are established tools for estimating uncertain soil properties and improving consolidation predictions \cite{GiodaSakurai1987,KellyHuang2015,ZhengEtAl2018,TianWang2023}. Here, the inferred coefficient is used to reconstruct and retain a complete pressure field at the decision time, alongside physical time and executed Action history. Withheld-future tests assess prediction beyond the observations used for inference, while the sensor experiments show how data quantity and placement affect the result. These findings are obtained under deliberately favorable conditions: the initial state is known, and only one effective consolidation coefficient is uncertain.

\subsection{Persistent-world branching and decision-oriented planning}

Repeated forward simulation and PDE-constrained optimization already permit comparisons among engineering interventions \cite{HinzeEtAl2009}. The specific role of the world-model formulation here is to retain a reconstructed physical state as a common starting point for these comparisons. Forked trials preserve the inferred coefficient, distributed state, physical time, and past Actions; only future drainage differs. The zero parent-state and parent-time drift confirms this separation in the implementation. The constrained planning example then selects among feasible trajectories. Its installation-weight crossover also shows that the preferred drainage layout depends on the objective function, not on an inherent superiority of one drainage family.

\subsection{Closed-loop updating and decision reliability under uncertainty}

Updating parameters from new measurements and revising construction decisions have precedents in the observational method and geotechnical digital twins \cite{BismutEtAl2024,PanEtAl2026,TianWangHuang2026,PanEtAl2026ClosedLoop}. In the present implementation, the updated coefficient is combined with the complete record of executed drainage to reconstruct the current pressure field. This avoids starting a new plan from a state inconsistent with the work already performed.

The Level VI results distinguish reconstruction accuracy from decision feasibility. Updating the environment estimate with observations through day $220$ reduces its relative error from $13.22\%$ to $1.73\%$; evaluating the pre-update and updated estimates at day $220$ gives state-reconstruction errors of $7.37\%$ and $1.03\%$, respectively. Nevertheless, the point-estimate plan falls just outside both terminal constraints when evaluated in the hidden reference world. Because the optimized trajectory approaches the constraint boundaries, remaining parameter uncertainty and discretization differences can change the feasibility assessment. Planning over a local coefficient interval yields a longer, higher-intensity intervention that satisfies the constraints in the 21 sampled environments and the independently discretized reference world. These checks support the benefit of uncertainty-aware recourse in this experiment, but they do not establish feasibility for every coefficient in a continuous interval or a probabilistic reliability level.

\subsection{Research positioning, limitations, and outlook}

The framework overlaps with geotechnical digital twins in its use of monitoring, inference, prediction, and decision support \cite{TianWangZhang2025,WangRezaeiHicks2025,TanEtAl2025,PanEtAl2026,PanEtAl2026ClosedLoop}. It also draws on the action-conditioned prediction used in world-model research \cite{HafnerEtAl2019,HafnerEtAl2019,SchrittwieserEtAl2020,KirchnerEtAl2026}. Its main distinction is computational organization: a stored physical state, inferred coefficient, time, and executed Action history can be continued or independently forked for intervention evaluation and replanning. The transition itself remains the governing consolidation equation rather than a learned surrogate. Thus, the proposed method complements established solvers, inverse analysis, and optimization techniques instead of replacing them.

The scope of the present experiments is limited to homogeneous linear consolidation, a single uncertain coefficient, known initial conditions, synthetic measurements, and idealized hydraulic sinks. The higher-resolution reference model checks consistency across discretizations but is not an independent field validation and does not capture model-form error. The local Jacobian-based interval excludes uncertainty in the initial state, heterogeneous properties, boundary conditions, intervention realization, and governing equations. Its 21-point validation is also insufficient to guarantee feasibility over the full continuous interval. Finally, the generalized engineering cost is illustrative rather than calibrated to a project. Further work should consider joint state--parameter inference, heterogeneous and coupled hydro-mechanical models, repeated monitoring and replanning, and field-based representations of interventions and cost.

\section{Conclusions}

This study developed a physics-based executable world model for consolidation that retains an inferred hydraulic environment, the distributed pore-pressure state, physical time, and executed engineering Actions. Sparse measurements are used for parameter inference and physics-consistent state reconstruction. The reconstructed state can then be saved, independently forked for drainage evaluation, and updated after partial intervention execution.

The physical transition reproduced the Terzaghi analytical solution with second-order spatial convergence. At $10\%$ measurement noise, the mean coefficient and withheld $500$-day prediction errors were $4.84\%$ and $5.04\%$, respectively. Snapshot-based branching maintained a common initial physical state across intervention trials. Under the assumed generalized cost function, constrained optimization selected a two-drain plan with a cost $22.2\%$ below that of the optimized one-drain alternative.

In the closed-loop experiment, successive measurements and replay of executed Actions reduced the environment error from $13.22\%$ to $1.73\%$ and the state-reconstruction error evaluated at the update time from $7.37\%$ to $1.03\%$. The point-estimate revision remained slightly infeasible in the independent reference world despite the improved estimates. By contrast, uncertainty-aware recourse satisfied both terminal constraints in all 21 sampled environments and the reference world, at the expense of longer drainage operation. This result underlines the need to assess engineering decisions against residual uncertainty, rather than judging a reconstructed physical world solely by parameter or prediction accuracy.

\section*{Acknowledgements}
This work was supported by the Xing Dian Talent Support Program of Yunnan Province (Grant No. XDYC-QNRC-2022-0764), the Yunnan Fundamental Research Projects (Grant No. 202401CF070043), and the Key Science and Technology Project of POWERCHINA Ltd (Grant No. DJ-ZDXM-2024-45).

\bibliographystyle{elsarticle-num-names}
\bibliography{cas-refs}

\end{document}